\documentclass[groupedaddress,superscriptaddress,amsmath,amssymb,aps,prl,
twocolumn,10pt,floatfix,longbibliography,footinbib]{revtex4-2}

\usepackage{amsmath,amssymb,amsfonts,bbm,color,graphicx}

\usepackage[utf8]{inputenc}
\usepackage[T1]{fontenc}

\usepackage[unicode=true,colorlinks=true]{hyperref}
\hypersetup{linkcolor=blue,citecolor=blue,urlcolor=blue}

\usepackage{bm}
\usepackage{dsfont}

\usepackage[normalem]{ulem}

\usepackage{wasysym}
\usepackage{braket}

\usepackage{slashed}

\newcommand{\iu}{\mathrm{i}} 
\newcommand{\eu}{\mathrm{e}} 
\newcommand{\du}{\mathrm{d}} 
\newcommand{\w}{\omega}
\newcommand{\hc}{\mathrm{h.c.}} 

\newcommand{\bvec}[1]{{\bm{#1}}}

\newcommand{\Uone}{\mathrm{U(1)}}
\newcommand{\SUtwo}{\mathrm{SU(2)}}

\newcommand{\ph}{\mathrm{\ph}}

\newcommand{\umat}[1]{{\underline{\underline{#1}}}}
\newcommand{\uvec}[1]{{\underline{#1}}}

\newcommand{\sumjj}{\Sigma_J} 
\newcommand{\wsplit}{\bar{\omega}_{\Delta \mathrm{ch.}}} 

\graphicspath{{./}{./figs/}}

\begin{document}


\title{Disorder-induced altermagnetism in quantum paramagnets}

\author{Urban F. P. Seifert}
\affiliation{Institut f\"ur Theoretische Physik, Universit\"at zu K\"oln, Z\"ulpicher Straße 77a, 50937 K\"oln, Germany}

\author{Matthias Vojta}
\affiliation{Institut f\"ur Theoretische Physik and W\"urzburg-Dresden Cluster of Excellence ctd.qmat, Technische Universität Dresden, 01062 Dresden, Germany}


\begin{abstract}
Altermagnets are collinearly ordered magnets with vanishing total moment which feature chirality-split magnons as well as spin-split electronic bands, thanks to their low symmetry. Here we demonstrate that altermagnetism can be induced in certain quantum paramagnets by the presence of non-magnetic defects. We consider a model of coupled dimers of spins 1/2 on a bilayer checkerboard lattice, with Heisenberg couplings obeying altermagnetic symmetries. This model has a gapped quantum paramagnetic phase, and we show that introducing magnetic vacancies renders this phase altermagnetic. We use field-theoretic techniques to determine the magnetic texture induced by a single vacancy, and we utilize an inhomogeneous bond-operator approach to study the induced order and its excitations as function of the defect concentration. We predict that percent-level defects are sufficient to produce bulk signatures of altermagnetism.
\end{abstract}

\date{\today}

\maketitle


Altermagnetism, a form of magnetic order combining properties of both ferro- and antiferromagnets, has become a topic of significant interest recently \cite{libor22a,smejkal_rev}.
Altermagnets are characterized by a compensated collinear staggered magnetization and spin-split electronic bands even in the absence of spin-orbit coupling, enabling magnetotransport phenomena relevant for spintronics applications.
Altermagnets also feature magnon bands which are split according to their magnetic quantum numbers, equivalent to chirality splitting.
The key microscopic ingredient to altermagnetism is that the magnetic sublattices are related by some lattice symmetry operation, for example rotations, but not translation or inversion \cite{libor22a,mcclarty24}. 
Beyond their potential for technological applications, the intertwinement of magnetic, orbital and electronic degrees of freedom in altermagnets has received significant attention in the past few years.

A number of materials have been identified as candidate altermagnets, such as RuO$_2$ \cite{feng22,tschirner23}, MnTe \cite{betancourt23}, CrSb \cite{reimers24} and quasi-2D oxychalcogenides such as KV$_2$Se$_2$O \cite{jiang25}.
Several of these display experimental signatures consistent with altermagnetism \cite{liu24,amin24,ding24,yamamoto25}, while the nature of magnetic ordering in some of these candidates remains under debate \cite{kessler24,smolyanyuk24,thapa26}.
On the level of theoretical models, the concept of altermagnetism has been generalized to amorphous systems \cite{ornellas26}, orbital magnetism \cite{pan26}, fractionalized spin liquids \cite{neehus25,scheurer25,erten25,sobral26}, and higher SU(N) spin symmetry \cite{consoli25}.

\begin{figure}[tb]
\includegraphics[width=0.9\columnwidth]{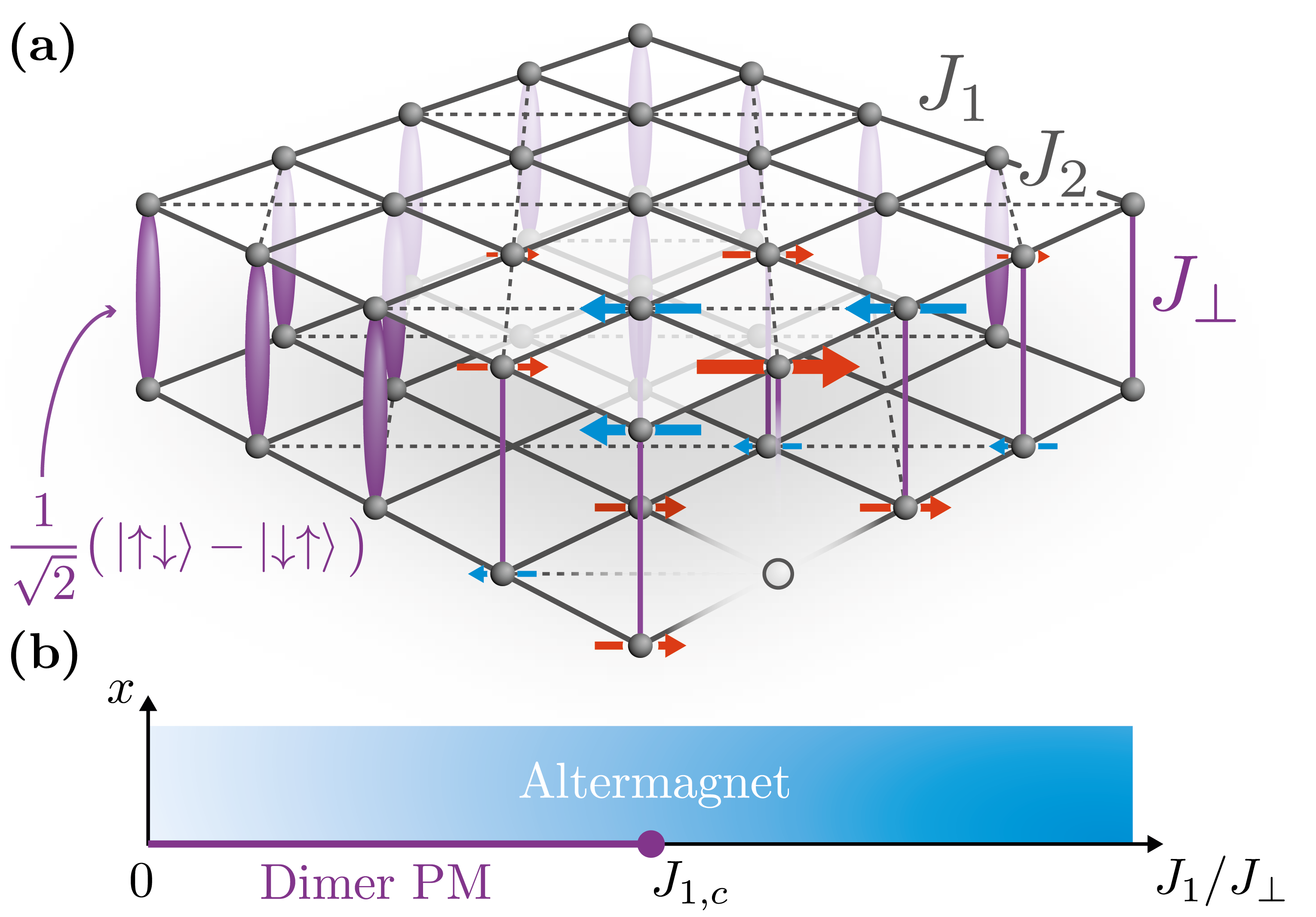}
\caption{
(a) Bilayer checkerboard lattice of spins $1/2$ with Heisenberg couplings $J_\perp$ (interlayer) and $J_{1,2}$ (intralayer). Second-neighbor $J_2$ couplings are arranged in AB stacking, for details see text. $J_\perp$ binds spins into interlayer singlets (violet ellipses), and a magnetic vacancy (open circle) creates an altermagnetic polarization cloud (arrows). %
(b) Schematic phase diagram as function of the coupling ratio $J_1/J_\perp$ and vacancy concentration $x$. $J_{1,c}$  marks the quantum phase transition between dimer paramagnet and altermagnet, for details see text.
Any finite $x$ induces altermagnetic order in the dimer paramagnetic host.
}
\label{fig:schem}
\end{figure}

In this paper, we uncover a novel arena for altermagnetism: We demonstrate that altermagnetic order and its associated excitation properties can be induced by crystalline defects, more specifically magnetic vacancies, in materials which are otherwise quantum paramagnetic at low temperatures. Vacancy-induced magnetic order has been discussed previously in spin-gapped paramagnets \cite{fukuyama96,nagaosa96,sigrist96,yasuda01,bobroff09,andrade12} and also observed experimentally, e.g., in Mg-doped TlCuCl$_3$ \cite{oosawa02}. It arises from the breaking of singlet dimers by vacancies, liberating confined magnetic moments whose order is mediated by spin correlations in the paramagnetic host. 
Here we generalize this concept to altermagnetism. We consider a model of coupled dimers with $d$-wave altermagnetic crystalline symmetries, i.e., the two sublattices of the bipartite lattice are not related by translation or inversion, but instead by $90^{\circ}$ rotations,  Fig.~\ref{fig:schem}(a). In the defect-free case, the model hosts both a quantum paramagnetic and an altermagnetic phase at $T=0$, separated by a quantum phase transition (QPT). Removing magnetic sites smears the QPT and induces altermagnetic order even deep in the paramagnet, Fig.~\ref{fig:schem}(b). This order is spatially inhomogeneous, but displays chirality-split magnons, similar to a clean $d$-wave altermagnet \footnote{Altermagnetic splitting in a system without translation symmetry has also been discussed for amorphous altermagnets \cite{ornellas26}.}.
We characterize the average magnon splitting and determine its dependence on defect concentration and model parameters. 


\begin{figure*}
\includegraphics[width=\textwidth]{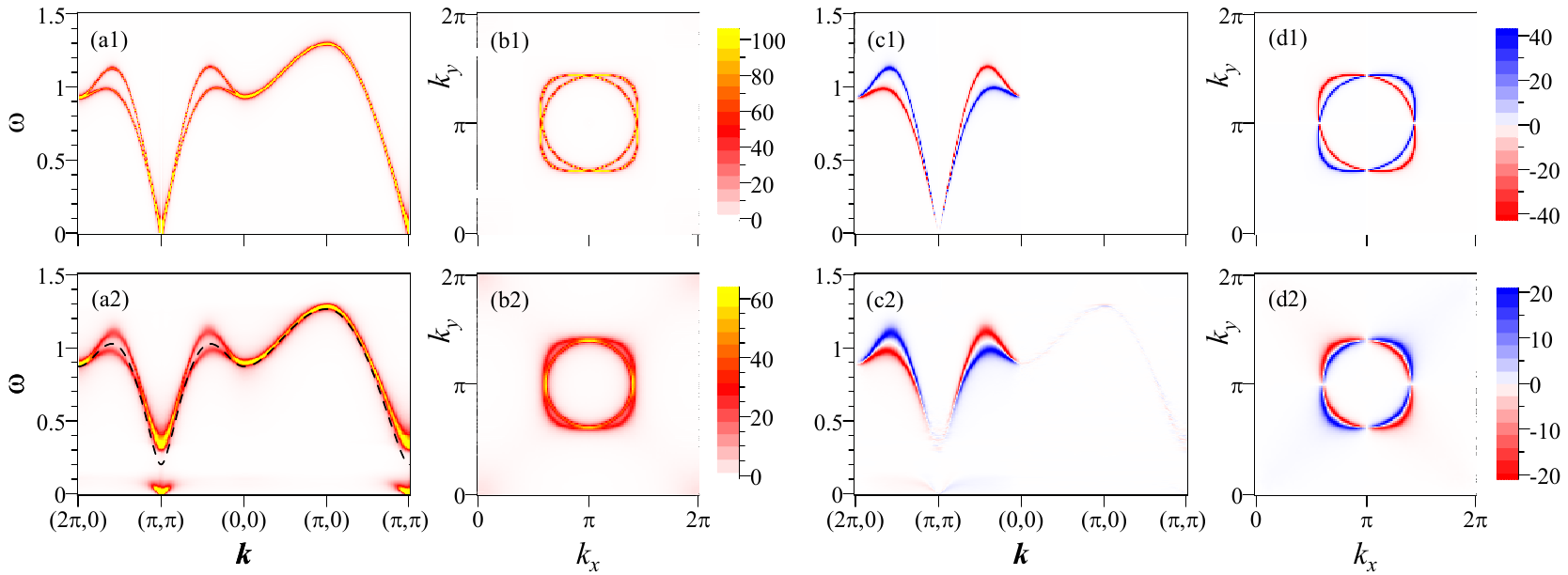}
\caption{
Spectral signatures of vacancy-induced altermagnetism from bond-operator theory.
Top: Vacancy-free altermagnetic system, $J_1=0.11$, $J_2=-0.3$.
Bottom: Quantum paramagnet with $x=5\%$ vacancies, $J_1=0.09$, $J_2=-0.3$.
The altermagnetic splitting is of comparable magnitude in both cases.
(a,b) Transverse dynamical susceptibility $\chi''_\perp(\bvec{k},\w)$ along a momentum-space path (a) and at fixed energy $\omega = 0.8$ (b).
(c,d) Chirality-resolved dynamical susceptibility $\chi''_{\mathrm{ch.}}(\bvec{k},\w)$, represented as in (a,b).
Spectra are shown with Lorentzian broadening of $\eta=0.008$ ($0.004$) in the top (bottom) panels; the disorder-induced broadening is much larger in the latter. The dashed line in (a2) represents the clean-limit dispersion of the quantum paramagnet.
}
\label{fig:dsf-cuts}
\end{figure*}

\textit{Model and phases in the clean limit.---}%
For concreteness, we consider a bilayer system of checkerboard Heisenberg models of $S=1/2$ moments with the Hamiltonian $H = H^{(1)} + H^{(2)} + H_\perp$ with antiferromagnetic ($J_\perp>0$) interlayer interactions
\begin{equation}
	H_\perp = J_\perp \sum_{\bvec{r}} \vec{S}_{\bvec{r},1} \cdot \vec{S}_{\bvec{r},2}
\end{equation} 
where $\bvec{r}=(r_x,r_y)^\top$.
Within each layer $l=1,2$, we take the Hamiltonian
\begin{equation}
	H^{(l)} = \sum_{\bvec{r}} \Big( J_1\!\sum_{\hat{\mu} = \hat{x},\hat{y}}\!\vec{S}_{\bvec{r},l} \cdot \vec{S}_{\bvec{r}+\hat{\mu},l} + J_2  \vec{S}_{\bvec{r},l} \cdot \vec{S}_{\bvec{r}+\hat{x}+ \eta_{\bvec{r},l} \hat{y},l} \Big)
\end{equation}
for $l=1,2$, where $J_1> 0$ is an antiferromagnetic nearest-neighbor interaction and $J_2<0$ is a ferromagnetic next-nearest-neighbor interaction across every other square plaquette. We distinguish between an ``AA stacking'' of the two checkerboard lattices, for which the square plaquettes with $J_2$ exchange are directly on top of each other, corresponding to $\eta_{\bvec{r},l} = (-1)^{r_x+r_y}$ for $l=1,2$, and an ``AB stacking'' geometry where the two checkerboards are displaced so that the crossed square plaquettes alternate between top and bottom layers, as illustrated in Fig.~\ref{fig:schem}(a).
In this case, $\eta_{\bvec{r},l} = (-1)^{r_x+r_y+(l-1)}$.
Both stackings preserve a $C_4^{(\mathrm{p})}$ lattice rotation symmetry about the center of any square plaquette. Crucially, the AA-stacked bilayer preserves the layer exchange symmetry $P_{12}: \vec{S}_{\bvec{r},1} \leftrightarrow \vec{S}_{\bvec{r},2}$, while layer exchange alone is not a symmetry of the AB stacking.

We first qualitatively discuss the phases of the model in the clean limit:
For $J_\perp \gg J_1,|J_2|$, a gapped quantum paramagnet is realized which is adiabatically connected to a product state of interlayer singlets.
For $J_\perp \ll J_1,|J_2|$, both stackings develop collinear order,
$\langle \vec{S}_{\bvec{r},l} \rangle = (-1)^\bvec{r} (-1)^{l-1} \vec{\phi}_0$, with the staggered magnetization $\vec{\phi}_0$ spontaneously breaking $\SUtwo$ spin-rotation symmetry. Crucially, the ordered phases can be distinguished by their residual symmetries:
Collinear order in the AA-stacked bilayer preserves a combination $R_{\hat{n}}(\pi)P_{12}$ of layer exchange $P_{12}$ and $\pi$-spin rotation $R_{\hat{n}}(\pi)$ about an axis $\hat{n}\perp\vec{\phi}_0$ perpendicular to the collinear order.
This enforces both a vanishing total magnetization and the degeneracy of magnons with opposite chiralities.
Thus, the AA stacking realizes a conventional antiferromagnet (even though the single-layer checkerboard Heisenberg model is a prototypical example of a 2D altermagnet \cite{kaushal25,thapa26,pupim26}).
In contrast, for AB stacking, $R_{\hat{n}}(\pi)P_{12}$ is no longer a symmetry.
While the combination of (plaquette-centered) $C_4^{(\mathrm{p})}$ lattice rotations and $\pi$-spin rotations $R_{\hat{n}}(\pi)C_4^{(\mathrm{p})}$ ensures moment compensation, it allows for a momentum-dependent splitting of opposite-chirality magnon bands. Therefore, the AB-stacked bilayer checkerboard lattice is an altermagnet.
In both stackings, there is a single QPT between the dimer paramagnetic and ordered phases, which can be accessed by varying the ratio $J_\perp/J_1$.

In the remainder of the paper, we will focus primarily on the AB-stacked bilayer. The main result of the paper, to be described below, is that this system develops impurity-induced altermagnetism in its nominally paramagnetic phase, i.e., for dominant $J_\perp$.


\textit{Phase diagram and altermagnetic excitations in the clean limit.---}%
For a quantitative description of the two phases and their excitations, we employ a bond-operator theory framework (see End Matter) \cite{sachdev90,vojta13}. Starting in the dimer quantum paramagnetic phase stabilized for large $J_\perp$, linearized bond-operator theory \cite{suppmat} predicts a continuous QPT into the magnetically ordered state at $J_{\perp} = \sumjj$ where $\sumjj \equiv 4 J_1 - 2 J_2$ is the mean intralayer exchange field on a given site, i.e., for fixed $J_2$ the transition occurs at $J_{1,c}=(J_\perp+2J_2)/4$. The ordered moment is then given by $\phi_0 = \gamma/2$ with $\gamma = \sqrt{1 - (J_\perp / \sumjj)^2}$, and we assume $\vec{\phi}_0 \parallel \hat{z}$ without loss of generality.

While the $\SUtwo$ spin rotation symmetry is spontaneously broken in the ordered phase, there exists a residual $\Uone$ symmetry of spin rotations around the ordering axis, generated by $S^z_\mathrm{tot}$ for an appropriate choice of quantization axis.
We may thus label excitations according to their quantum numbers $m^z$:  we find four modes with $m^z  =\pm 1$, which are understood as transverse magnons associated with the four moments per unit cell, and two gapped longitudinal modes with $m^z = 0$.

Spectral signatures of the one-magnon excitations appear in the imaginary part of the transverse dynamical spin susceptibility $\chi''_\perp(\bvec{k},\omega) = \chi''_{+-}(\bvec{k},\omega)+\chi''_{-+}(\bvec{k},\omega)$, which is accessible via the dynamical spin structure factor measured in inelastic neutron scattering.
In Figs.~\ref{fig:dsf-cuts}(a1,b1) we show $\chi''_\perp(\bvec{k},\omega)$ for the AB-stacked system. We note that $\bvec{k}=(k_x,k_y,k_z)$ is a three-dimensional momentum, with $k_z=0,\pi$ for a bilayer, and we focus on $k_z=\pi$ which probes the fluctuations of $(S_{\bvec{r},1} - S_{\bvec{r},2})$.

In the AA-stacked bilayer, the transverse modes with chirality $m^z = +1$ and $m^z = -1$ are degenerate, as expected for conventional antiferromagnets.
This degeneracy is enforced by the $R_{\hat{n}}(\pi) P_{12}$-symmetry of the ordered state which interchanges the chirality of the transverse modes but preserves crystal momentum $\bvec{k}$.
In contrast, because the AB-stacked bilayer does not preserve $P_{12}$, the chiral magnon bands generally become energy-split. However, the residual $R_{\hat{n}}(\pi) C_{4}^{(p)}$-symmetry constrains the dispersion of the transverse modes as
\begin{equation} \label{eq:d-wave-splitting}
	\varepsilon_{m^z=\pm1}^{(n)}(k_x,k_y) = \varepsilon_{m^z=\mp1}^{(n)}(-k_y,k_x),
\end{equation}
where $n=1,2$ is a magnon band index \footnote{%
Here, the four transverse modes (two per chirality) are counted in the reduced Brillouin zone of a bilayer checkerboard lattice. In the AB-stacked system, with $P_{12} T_{\hat{x}}$-symmetry, the dynamical spin susceptibility at $k_z=\pi$ probes a single transverse branch (per chirality) across the unfolded square-lattice Brillouin zone. The symmetry implies that the $k_z=0$ susceptibility probes the same dispersions shifted by an in-plane momentum of $(\pi,\pi)$. 
}.
Thus, the transverse modes in the AB stacking geometry are chirality-split with a $d_{xy}$-wave momentum space form factor,~explicitly $\varepsilon^{(n)}_{m^z = +1}(\bvec{k}) - \varepsilon^{(n)}_{m^z = -1}(\bvec{k}) = 2 J_2 \gamma \, k_x k_y + \mathcal{O}(\bvec{k}^4)$: this splitting is the defining characteristic of a $d$-wave altermagnet.

While a finite splitting of the transverse one-magnon modes is visible in the total transverse dynamical spin susceptibility $\chi''_\perp(\bvec{k},\omega)$, Fig.~\ref{fig:dsf-cuts}(a1,b1), the chiral nature of magnon bands and the $d$-wave form factor of the splitting are particularly evident in the chirality-resolved dynamical susceptibility $\chi''_{\mathrm{ch}.}(\bvec{k},\omega) = \chi_{+-}''(\bvec{k},\omega) - \chi''_{-+}(\bvec{k},\omega)$ which is accessible via polarized neutron scattering \cite{mcclarty25}.
We show $\chi''_{\mathrm{ch}.}(\bvec{k},\omega)$ for the altermagnetic phase in the AB-stacked bilayer in Fig.~\ref{fig:dsf-cuts}(c1,d1).


\textit{Magnetic textures induced by a single vacancy.---}%
We now consider the dimer paramagnetic phase for $J_\perp > \sumjj$ (corresponding excitation spectra, featuring threefold degenerate triplon bands, are shown in the SM \cite{suppmat}) and discuss its response to a single vacancy: removing a spin leaves an uncompensated spin-1/2 on the remaining site of the broken dimer.
Interactions between the dimers then dress this moment with virtual triplon excitations, corresponding to a (weak) polarization of spins in the vicinity of the vacancy.
The resulting texture can be characterized by coarse-grained order-parameter variables, i.e.~staggered magnetization $\vec{\phi}(\bvec{r})$ and uniform magnetization $\vec{M}(\bvec{r})$.

\begin{figure}[b]
\includegraphics[width=\columnwidth]{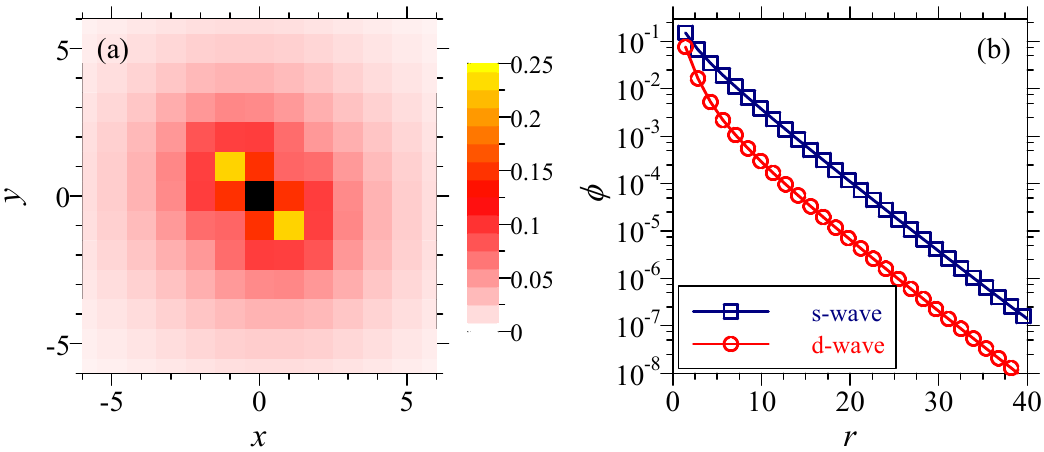}
\caption{
Vacancy-induced texture in the AB-stacked bilayer from bond-operator theory.
(a) Spatial profile of the staggered magnetization $\phi(\bvec{r})$ around the vacancy site at $\bvec{r}=0$ (black).
(b) Decomposition of the texture into its $s$-wave and $d$-wave components, showing $\phi_{s,d}(r)=[\phi(r\hat{e}_{1,1})\pm \phi(r\hat{e}_{1,-1})]/2$, with unit vectors $\hat{e}_{1,\pm1}=(\hat{x}\pm\hat{y})/\sqrt{2}$. Both texture components decay exponentially with distance $r$ to the vacancy, with a decay length of $\xi\approx 3.0$.
Model parameters are $J_\perp=1$, $J_1=0.09$, $J_2=-0.3$.
}
\label{fig:alm_texture}
\end{figure}

Importantly, if the quantum dimer paramagnet arises as the disordered phase of a bilayer altermagnet, as is the case in the AB stacking, the vacancy-induced textures must necessarily transform non-trivially under the crystal's point group symmetries. This follows from the fact that by definition in an altermagnet the two magnetic sublattices must be related by non-trivial point group symmetry operations, which become explicitly broken by the introduction of a vacancy; see also Ref.~\onlinecite{burkard26} for a discussion of defect textures in ordered 2D altermagnets.

To study isolated vacancies and investigate the vacancy-induced magnetic texture, we use real-space bond-operator theory as described in the End Matter, see also Ref.~\onlinecite{suppmat}.
A numerical result for the defect-induced staggered magnetization is shown in Fig.~\ref{fig:alm_texture}.
This verifies the non-trivial spatial structure: The texture can be decomposed into $s$-wave and $d_{xy}$-wave components (corresponding to the A$_{\mathrm{1g}}$ and B$_{\mathrm{2g}}$ irreducible representations of the point group D$_{\mathrm{4h}}$, respectively), both decaying exponentially with the bulk magnetic correlation length.

The vacancy-induced magnetic textures can be obtained from low-energy field theory:
the gapped paramagnetic phase can be described by an $\mathrm{O}(3)$-symmetric field theory for the fluctuating staggered magnetization as the bulk order parameter field $\vec{\phi}(\bvec{r},\tau)$ (in imaginary time $\tau$),
\begin{multline}
	S_\mathrm{b}[\phi] = \int \du \tau \int \du^2 \bvec{r} \Bigg[ \frac{1}{2} (\partial_\tau \vec{\phi})^2 + \frac{c^2}{2} (\nabla \vec{\phi})^2 \\
	 + \iu g_\mathrm{A} \vec{\phi} \cdot (\partial_\tau \vec{\phi} \times 2 \partial_x \partial_y \vec{\phi}) + \frac{r_0}{2} \vec{\phi}^2 + \frac{u}{4} \big( \vec{\phi}^2 \big)^2 \Bigg],
\end{multline}
where $c$ is a velocity, $r_0$ is a mass parameter that determines the gap of triplon excitations in the paramagnetic phase, $u >0 $ is a quartic self-interaction, and $g_\mathrm{A}$ is the dynamical altermagnetic coupling \cite{lundemo25} that is also responsible for the chiral $d$-wave splitting of transverse magnon modes once the order-parameter field condenses (for $r_0 < 0$).

The vacancy-induced moment is described by a (free) spin-$1/2$ field $\vec{n}(\tau)$, the dynamics of which is governed by a Berry term $S_\mathrm{m}[\vec{n}]= -\eta_{s,l} \int \du \tau  \, \iu S \vec{A}(\vec{n}) \cdot \partial_\tau \vec{n}$ with $\nabla_{\vec{n}} \times \vec{A} = \vec{n}$. The sign $\eta_{s,l} = (-1)^s (-1)^{l-1}$ depends on the magnetic sublattice of the vacancy, where we define $(-1)^s = \pm 1$ for $A$($B$)-sublattices on the lattice of dimers \footnote{On the lattice, where the discrete $\bvec{r}=(r_x,r_y)$ are dimer coordinates, $\eta_{s,l}$ coincides with the previously defined $\eta_{\bvec{r},l}$. In the field theory, where $\bvec{r}$ is a continuous coordinate with the vacancy placed at the origin, we explicitly retain the sublattice label via $\eta_{s,l}$.}. 

Finally, bulk and defect are coupled via
\begin{multline}
\label{eq:s-vac}
	S_\mathrm{bm}[\vec{\phi},\vec{n}] = \int \du \tau \Big[ - \gamma_0 \vec{n}(\tau) \cdot \vec{\phi}(\bvec{r}=0,\tau)\\
	 - \eta_{s,l} \gamma_A \vec{n}(\tau) \cdot 2 \partial_x \partial_y \vec{\phi}(\bvec{r}=0,\tau) + \dots \Big],
\end{multline}
where $\gamma_0$ is a defect coupling which is a relevant perturbation at the decoupled fixed point \cite{vojta00}, and $\gamma_A$ is an irrelevant coupling which, however, determines the leading spatial anisotropy of the vacancy-induced texture.
Matching $S_\mathrm{bm}$ to the classical lattice model with one missing spin \cite{suppmat} shows that in the AB stacking the bare coupling is given by $\gamma_A \sim J_2$.

Considering the impurity moment to be polarized along some direction $\hat{n}_0$ in spin space, we obtain the vacancy-induced staggered magnetization from the full action $S= S_\mathrm{b}+S_\mathrm{m} +S_\mathrm{bm}$ via bare perturbation theory to leading order in $\gamma_0, \gamma_A$ as \cite{suppmat}
\begin{equation} \label{eq:n-texture-single-vac}
	\langle \vec{\phi}(\bvec{r}) \rangle \approx \hat{n}_0 \frac{1}{2\pi c^2} \left[\gamma_0 K_0(r/\xi) + \eta_{s,l} \frac{\gamma_A}{\xi^2} \sin(2 \theta) K_2(r / \xi) \right],
\end{equation}
where we write $\bvec{r} = r(\cos \theta,\sin \theta)^\top$, $\xi$ is the correlation length in the gapped paramagnet, and $K_n(z)$ denote the modified Bessel functions of second kind with the large-$z$ asymptotes $K_n(z) \sim \sqrt{\pi/(2z)} \eu^{-z}$ for $n\geq 0$. The two terms in Eq.~\eqref{eq:n-texture-single-vac} correspond precisely to the $s$-wave and $d_{xy}$-wave components shown in Fig.~\ref{fig:alm_texture} (note that $2r_x r_y / |r|^2 = \sin 2\theta$).

The field-theoretic framework presented here further shows that a vacancy induces an exponentially decaying texture in the uniform magnetization, with a characteristic $d_{xy}$-wave component arising already at first order in the defect couplings, see the SM for more details~\cite{suppmat}.
This is to be contrasted with conventional gapped bilayer paramagnets, where a magnetization texture only emerges at second order in $\gamma_0$, upon accounting for the vacancy's spin dynamics~\cite{vojta00}.


\begin{figure}[bt]
\includegraphics[width=\columnwidth]{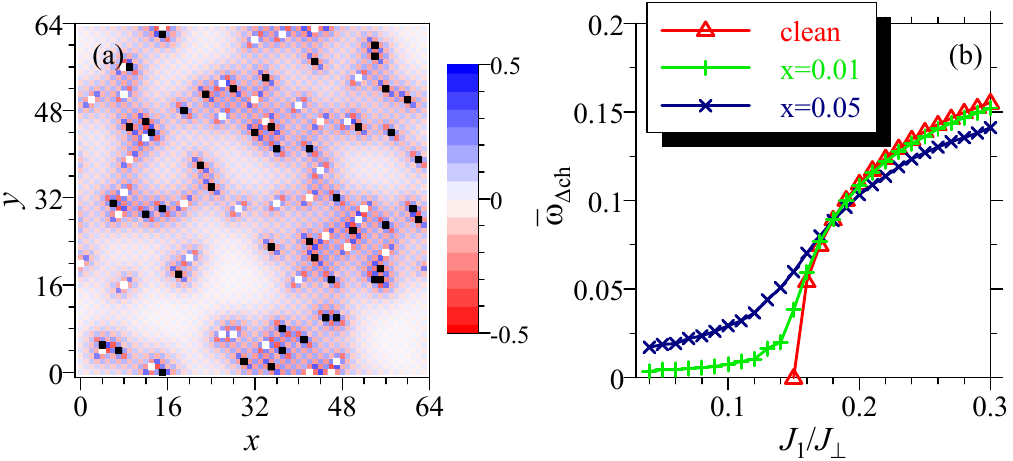}
\caption{
(a) Spatial profile of the layer-staggered magnetization, $\langle S^z_{\bvec{r},1}-S^z_{\bvec{r},2} \rangle$,  for a system of $64^2$ dimers and $x=1\%$ of vacancies. Black (white) sites correspond to vacancies on sites with $\eta_{\bvec{r},l}=\pm 1$, respectively. Model parameters are $J_1=0.09$, $J_2=-0.3$.
(b) Altermagnetic mode splitting $\wsplit$, Eq.~\eqref{eq:wsplit}, as function of $J_1$ for different $x$, with $J_2=-0.2$ fixed. The clean-limit QPT is at $J_{1,c}=0.15$. 
}
\label{fig:wsplit}
\end{figure}

\textit{Altermagnetism stabilized by finite vacancy density and chiral magnons.---}%
We now consider a finite number of vacancies, i.e., we remove single spins with a probability of $x$. For a dilute density $n_{\mathrm{vac}} \xi^2 \ll 1$, the vacancy-induced spin textures can be approximated by those of the single-vacancy problem, with the bulk field $\vec{\phi}(\bvec{r},\tau)$ mediating interactions between the vacancy moments. Integrating out the gapped field $\vec{\phi}$ gives rise to exponentially decaying effective interactions between the vacancies \cite{nagaosa96,vojta00}.

Crucially, in a bipartite system, the induced effective interactions are unfrustrated \cite{sigrist96}, and thus long-range order of the vacancy moments emerges at $T=0$.
As each vacancy moment is dressed by a staggered spin texture, Eq.~\eqref{eq:n-texture-single-vac}, ordering of vacancy moments also induces \emph{bulk} long-range magnetic order.
Thus, if the resulting collinear order satisfies the symmetry requirements for altermagnetism, a finite density of vacancies induces altermagnetism in an otherwise paramagnetic host -- this is the key result of this paper.

We demonstrate the phenomenon of defect-induced altermagnetism using the bond-operator approach \cite{suppmat}. Fig.~\ref{fig:dsf-cuts} compares excitation spectra of the clean and disordered systems; more results can be found in the supplement \cite{suppmat}.  The gapped paramagnet, $J_\perp > \sumjj$, doped with $x=5\%$ magnetic vacancies, shows a $d$-wave splitting of the excitation modes very similar to that of the clean system in its altermagnetic phase, $J_\perp < \sumjj$. Notably, disorder averaging restores the altermagnetic symmetry, i.e., $\chi''_{\mathrm{ch.}}(\bvec{k},\w)=-\chi''_{\mathrm{ch.}}(C_4\bvec{k},\w)$.
In addition, the vacancy-doped system displays low-energy spectral weight inside the clean-limit spin gap, reflecting vacancy-induced symmetry-breaking order, and disordered-broadened modes. The magnetic order is inhomogeneous and strongest near the vacancies, Fig.~\ref{fig:wsplit}(a). This figure also shows that the direction of the $(s+d)$-wave magnetic texture correlates with the magnetic sublattice of the vacancy, in line with Eq.~\eqref{eq:n-texture-single-vac}.

Remarkably, the defect-induced altermagnetic mode splitting is comparable to that of the clean system. To quantify this splitting, we introduce
\begin{equation}
    \wsplit = \Big| \frac{1}{N_d} \sum_{\bvec{k}} f(\bvec{k}) \frac{2\int_0^\infty \du\w\,\w\,\chi''_{\mathrm{ch.}}(\bvec{k},\w)}{\int_0^\infty \du \w \,\chi''_\perp(\bvec{k},\w)} \Big|,
\label{eq:wsplit}
\end{equation}
measuring the Brillouin-zone averaged splitting observable in $\chi''_{\mathrm{ch.}}$, with $f(\bvec{k}) = 2\sin k_x \sin k_y$ being the lattice $d_{xy}$-wave form factor and $N_d$ the number of dimer sites. In the clean system, the splitting evaluates to $\wsplit = |J_2\gamma|$ with $\gamma=2 \phi_0$ \cite{suppmat}, i.e., it vanishes as $\sqrt{1-(J_\perp/\sumjj)^2}$  at the QCP.
The evolution of the splitting with the defect concentration $x$ and the distance to the QCP is shown in Fig.~\ref{fig:wsplit}(b).
While disorder-induced broadening may obscure the splitting in $\chi''_\perp$, it is clearly discernible in $\chi''_{\mathrm{ch.}}$; this remains true farther away from criticality and for $x$ as low as $1\%$ \cite{suppmat}.


\textit{Conclusion.---}%
We have presented general arguments and numerical computations demonstrating the phenomenon of defect-induced altermagnetism in coupled-dimer quantum paramagnets. The resulting state is a spatially inhomogeneous magnet which displays disorder-broadened but chirality-split magnon modes which can be probed by polarized inelastic neutron scattering. Experimentally, magnets with a layered checkerboard lattice exist, for instance in the family of oxychalcogenides \cite{jiang25}, and it appears worthwhile to search for bilayer realizations.

Our considerations can be straightforwardly generalized to three space dimensions. Related impurity-induced altermagnetism may also occur in paramagnetic metals or semimetals doped with magnetic impurities, provided that the lattice displays altermagnetic symmetries.


\textit{Acknowledgements.---}%
We thank R.~Burkard, P. M. Cônsoli, D. G. Joshi, and M.~S.~Scheurer for discussions and collaboration on related projects.
This work has been funded by the Deutsche Forschungsgemeinschaft (DFG, German Research Foundation) through SFB 1238 (project-id 277146847), SFB 1143 (project-id 247310070), the W\"urzburg-Dresden Cluster of Excellence on Complexity, Topology and Dynamics in Quantum Matter -- \textit{ctd.qmat} (EXC 2147, project-id 390858490), the Emmy-Noether Program (project-id 544397233), and Priority Program SPP~2558 (project-id 581448527).
%


\textit{AI usage statement.---}%
We have used OpenAI~GPT-6.2~Astra for cross-checking analytical calculations, verifying consistency of analytical and numerical results, and editorial proofreading.


\nocite{kotov98,syrom18,batista25,joshi26,wessel05,meier26}
\bibliography{amdimerdisorder.bib}


\appendix

\section{End Matter}


\textit{Bond-operator theory for coupled-dimer magnets.---}%
For a quantitative description, we employ the bond-operator formalism \cite{sachdev90,bop_gen,vojta13,larged1,larged2}.
To this end, for each dimer at position $\bvec{r}$, we represent the spin in layer $l=1,2$ in terms of four bosonic modes $s, t_\alpha$ with $\alpha=x,y,z$ as $S^\alpha_{l} = (-1)^{l-1} \left(s^\dagger t_\alpha + t_\alpha^\dagger s \right)/2 - \iu \epsilon^{\alpha \beta \gamma} t_\beta^\dagger t_\gamma / 2$.
The physical four-dimensional dimer Hilbert space, containing a singlet and three triplet states, is spanned by $s^\dagger \ket{0}$ and $t_\alpha^\dagger \ket{0}$ where $\ket{0}$ is the vacuum of bosonic modes, i.e., physical states obey the constraint
\begin{equation} \label{eq:constraint}
	s^\dagger s + \sum_\alpha t_\alpha^\dagger t_\alpha = 1.
\end{equation}
Inserting this representation, the Hamiltonian thus maps onto a problem of strongly interacting bosons.
Within a mean-field approximation, a ground state can be found by minimizing $\braket{\psi_\mathrm{var} | H| \psi_\mathrm{var}}$ in the space of product states
\begin{equation} \label{eq:psi-var}
	\ket{\psi_\mathrm{var}} = \prod_{\bvec{r}} (u_\bvec{r}^0 s_\bvec{r}^\dagger + u_\bvec{r}^\alpha t_{\bvec{r},\alpha}^\dagger) \ket{0}
\end{equation}
with the variational parameters $\uvec{u}_\bvec{r} = (u^0_\bvec{r}, \vec{u}_\bvec{r}) \in \mathbb{C}^4$ with normalization $\uvec{u}^\dagger_\bvec{r} \uvec{u}_\bvec{r} = 1$. Note that $\ket{\psi_\mathrm{var}}$ may be understood as a condensate of a linear combination of $s$ and $t_\alpha$ bosons on each site. For disordered systems with inhomogeneous couplings, the variational parameters $\uvec{u}_\bvec{r}$ are determined numerically.
Once a variational ground state has been found, we determine its quasiparticle excitations in a harmonic approximation. To this end, we transform $\uvec{\Psi}_\bvec{r}=(s_\bvec{r},t_{x,\bvec{r}},t_{y,\bvec{r}},t_{z,\bvec{r}})^\top$ to a local reference frame $\uvec{\Psi}_\bvec{r}'=\umat{U}_\bvec{r}\uvec{\Psi}_\bvec{r}$ such that condensing the component $\Psi'_{0,\bvec{r}}$ yields the variational reference state.
A theory for fluctuations on top of the condensate is constructed via a generalized Holstein–Primakoff transformation, $\Psi'_{0,\bvec{r}}, {{\Psi'}^\dagger_{0,\bvec{r}}} = \sqrt{1-\sum_{\alpha=1}^3 {\Psi_{\alpha,\bvec{r}}'}^\dagger \Psi_{\alpha,\bvec{r}}'}$.
Expanding the square root, the Hamiltonian can be organized as $H= H_0 + H_1 + H_2 + H_3 + \dots$, where $H_n$ contains $n$ bosonic operators $\Psi'_{i,\bvec{r}}$.
Here, $H_0$ is the variational energy and the linear piece $H_1$ vanishes if the reference state corresponds to a saddle point.
The harmonic theory for fluctuations above the saddle point is given by $H_2$, which takes the form (we omit writing primes for the bosonic operators)
\begin{equation}
	H_2 = \sum_{\bvec{r},\bvec{r}'} \sum_{\alpha,\beta=1}^3 \left[A^{\alpha\beta}_{\bvec{r},\bvec{r}'} \Psi_{\alpha,\bvec{r}}^\dagger \Psi_{\beta,\bvec{r}'} + \left(B^{\alpha \beta}_{\bvec{r},\bvec{r}'} \Psi_{\alpha,\bvec{r}} \Psi_{\beta,\bvec{r}'} + \hc \right) \right].
\end{equation}
The eigenmodes of $H_2$ are found by a bosonic Bogoliubov transformation, which for inhomogeneous systems must be carried out directly in real space.
Our approach yields the same harmonic Hamiltonian as a projector-based implementation of the hard-core constraint as in Refs.~\cite{larged1,larged2}, but becomes impractical for systematic perturbative expansions beyond harmonic order. 

In the clean limit, translation invariance allows us to proceed analytically:
Without loss of generality we assume that the staggered magnetization $\vec{\phi}_0 \parallel \hat{z}$ in the ordered phase.
Then, we specify a one-parameter family of variational states that interpolates between the two limiting regimes of $J_\perp \ll J_1,|J_2|$ and $J_\perp \gg J_1,|J_2|$ via $\uvec{u}_\bvec{r} = (\cos \theta,0,0,(-1)^\bvec{r} \sin \theta)$.
Here, $\theta = 0$ yields a product state of singlets on each interlayer dimer while $\theta = \pi /4$ corresponds to an antiparallel alignment of ordered moments along the $\hat{z}$-axis.


\end{document}



\title{Supplemental Material:\\
Disorder-induced altermagnetism in quantum paramagnets}

\author{Urban F. P. Seifert}
\affiliation{Institut für Theoretische Physik, Universität zu Köln, Zülpicher Straße 77a, 50937 Köln, Germany}

\author{Matthias Vojta}
\affiliation{Institut für Theoretische Physik and Würzburg-Dresden Cluster of Excellence ctd.qmat, Technische Universität Dresden, 01062 Dresden, Germany}


\date{\today}

\maketitle

\tableofcontents


\section{Bond-operator theory in the clean limit}%
We consider the bilayer checkerboard lattice as introduced in the main text. For explicit calculations that treat both AA and AB stacking geometries on equal footing, it is convenient to pick a four-site unit cell within which each site is labelled by a layer index $l$ and a ``dimer sublattice'' index $s=A,B$. In each layer, we may allow for distinct next-nearest interactions across every other square plaquette, such that the Hamiltonian can be written as
\begin{multline} \label{eq:h-cb}
	H = J_1 \sum_{l=1,2} \sum_{\bvec{r} \in \uc} \sum_{\hat{\mu} =0, \hat{x}+\hat{y}, -\hat{x}+\hat{y},2 \hat{y}} \vec{S}_{\bvec{r}+\hat{\mu},l,A} \cdot \vec{S}_{\bvec{r},l,B} \\
	+ \sum_{l=1,2} \left[J_2^{(l)}  \sum_{\bvec{r} \in \uc} \left(\vec{S}_{\bvec{r},l,A} \cdot \vec{S}_{\bvec{r}+\hat{x}+\hat{y},l,A} + \vec{S}_{\bvec{r},l,B} \cdot \vec{S}_{\bvec{r}+\hat{x}-\hat{y},l,B} \right)
	+ {J_2^{\prime(l)}} \sum_{\bvec{r}\in \uc} \left(\vec{S}_{\bvec{r},l,A} \cdot \vec{S}_{\bvec{r}+\hat{x}-\hat{y},l,A} + \vec{S}_{\bvec{r},l,B} \cdot \vec{S}_{\bvec{r}+\hat{x}+\hat{y},l,B} \right) \right] \\
	+ J_\perp \sum_{\bvec{r}\in \uc} \sum_{s=A,B} \vec{S}_{\bvec{r},1,s} \cdot \vec{S}_{\bvec{r},2,s},
\end{multline}
where the sum over unit cells extends over $\bvec{r} = i_1 \bvec{n}_1 + i_2 \bvec{n}_2$ with $i_1, i_2 \in \mathbb{Z}$ and lattice vectors $\bvec{n}_1 = (1,1)^\top$ and $\bvec{n}_2 = (-1,1)^\top$ such that the reciprocal lattice vectors are given by $\bvec{g}_1 = (\pi,\pi)^\top$ and $\bvec{g}_2 = (-\pi,\pi)^\top$, and the dimer sublattices $A,B$ are located at $\bvec{r}$ and $\bvec{r} + \hat{y}$, respectively.

The AA-stacked bilayer checkerboard lattice model as discussed in the main text then corresponds to the choice $J_2^{(1)} = J_2^{(2)} \neq 0$ and $J_2^{\prime(1)} = J_2^{\prime(2)} = 0$ (or vice versa), and the AB stacking geometry is realized by $J_2^{(1)} = J_2^{\prime(2)} \neq 0$ and $J_2^{\prime(1)} = J_2^{(2)} = 0$ (or vice versa).

\subsection{Bond-operator representation of $S=1/2$}

Within bond-operator theory \cite{sachdev90}, the two spins on each dimer, labelled by their layer index $l=1,2$, can be represented in terms of four auxiliary bosons $s,t_\alpha$ associated with each dimer,
\begin{equation} \label{eq:bond-op-defin}
	S^\alpha_{1/2} = \frac{1}{2} \left( \pm s^\dagger t_\alpha \pm t_\alpha^\dagger s - \iu \epsilon^{\alpha \beta \gamma} t_\beta^\dagger t_\gamma \right)
\end{equation}
The singlet and triplet states are then understood as occupying a single boson on top of the vacuum state $\ket{0}$ as $\ket{s} = s^\dagger \ket{0}$ and $\ket{t_\alpha} = t_\alpha^\dagger \ket{0}$, and to project out unphysical states the constraint
\begin{equation} \label{eq:constraint}
	s^\dagger s + \sum_\alpha t_{\alpha}^\dagger t_\alpha = 1
\end{equation}
must be enforced for each dimer.
Within this constrained subspace, using Eq.~\eqref{eq:bond-op-defin}, the interlayer interaction between two spins on each interlayer dimer becomes
\begin{equation} \label{eq:exact-interlayer}
	\vec{S}_1 \cdot \vec{S}_2 = - \frac{3}{4} s^\dagger s + \frac{1}{4} \sum_{\alpha=x,y,z} t_\alpha^\dagger t_\alpha.
\end{equation}

\subsection{SU(4) transformation to local frame}

As discussed in the main text, we consider the variational state $\ket{\psi} = \prod_{\bvec{r}\in \uc} \prod_{s=A,B} \ket{\psi_s}_\bvec{r}$ which is a product state of
\begin{equation} \label{eq:psi-a-b}
	\ket{\psi_A}=\cos\theta\ket{s}+\sin\theta\ket{t_z},
	\qquad
	\ket{\psi_B}=\cos\theta\ket{s}-\sin\theta\ket{t_z}
\end{equation}
on $A$ (``even'') and $B$ (``odd'') dimers, where the angle $\theta$ is to be determined variationally. Eq.~\eqref{eq:psi-a-b} thus corresponds to a one-parameter family of variational states that interpolate between a product state of singlets on each interlayer bond and a product state of local moments with a staggered magnetization along the $\hat{z}$-axis in spin space (without loss of generality) \cite{bop_gen}.

The states $\ket{\psi_A}$ and $\ket{\psi_B}$ in Eq.~\eqref{eq:psi-a-b} correspond to occupying a linear combination of the bosonic $s$ and $t^z$ modes on top of the bosonic vacuum.
It is convenient to perform a $\SUfour$ transformation (up to an irrelevant global phase) into a local reference frame on the two sublattices
\begin{equation} \label{eq:su-4-defin}
	\begin{pmatrix}
		c_A \\ t_{+,A} \\ t_{-,A} \\ d_A
	\end{pmatrix} = \begin{pmatrix}
		\cos \theta & 0 & 0 & \sin \theta \\
		0 & \frac{1}{\sqrt{2}} & -\frac{\iu}{\sqrt{2}} & 0 \\
		0 & \frac{1}{\sqrt{2}} & +\frac{\iu}{\sqrt{2}} & 0 \\
		\sin \theta & 0 & 0 & -\cos \theta
	\end{pmatrix} \begin{pmatrix}
		s_A \\ t^x_A \\
		t^y_A \\ t^z_A \end{pmatrix}
		\quad \text{and} \quad
	\begin{pmatrix}
		c_B \\ t_{+,B} \\ t_{-,B} \\ d_B
	\end{pmatrix} = \begin{pmatrix}
		\sin \theta & 0 & 0 & \cos \theta \\
		0 & \frac{1}{\sqrt{2}} & -\frac{\iu}{\sqrt{2}} & 0 \\
		0 & \frac{1}{\sqrt{2}} & +\frac{\iu}{\sqrt{2}} & 0 \\
		\cos \theta & 0 & 0 & -\sin \theta
	\end{pmatrix} \begin{pmatrix}
		s_B \\ t^x_B \\
		t^y_B \\ t^z_B \end{pmatrix},
\end{equation}
such that condensing the $c$ ($d$)-boson on even (odd) dimers yields the states in Eq.~\eqref{eq:psi-a-b}, $\ket{\psi_A} = c_A^\dagger \ket{0}$ and $\ket{\psi_B} = d_B^\dagger \ket{0}$.
We further introduced the ``chiral'' operators $t_\pm = (t_x \mp \iu t_y)/\sqrt{2}$ such that the $z$-component of the total spin on each interlayer dimer becomes diagonal,
\begin{equation}
	S^z_{l=1} + S^z_{l=2} = -\iu (t_x^\dagger t_y - t_y^\dagger t_x) = t_+^\dagger t_+ - t_-^\dagger t_-.
\end{equation}
Further note that under the $\SUfour$ basis change, the constraint Eq.~\eqref{eq:constraint} becomes
\begin{equation} \label{eq:constraint-cd}
	c^\dagger c + d^\dagger d + t_+^\dagger t_+ + t_-^\dagger t_- = 1.	
\end{equation}
In this local reference frame, using Eq.~\eqref{eq:exact-interlayer} the Heisenberg interaction on interlayer dimers becomes (here we use $(-1)^s = \pm 1$ for $s=A,B$ dimers)
\begin{multline}\label{eq:exact-interlayer-cd}
	\vec S_{1,s}\cdot\vec S_{2,s}
	=\left(-\frac{1}{4} - \frac{(-1)^s}{2} \cos2\theta\right) c_s^\dagger c_s
	+\left(-\frac{1}{4} + \frac{(-1)^s}{2} \cos2\theta\right) d_s^\dagger d_s\\
	-\frac{\sin2\theta}{2} \left(c_s^\dagger d_s + d_s^\dagger c_s\right)
	+\frac{1}{4} \left(t_{+,s}^\dagger t_{+,s} + t_{-,s}^\dagger t_{-,s}\right).
\end{multline}
We write the spin operators in the local frame as
\begin{subequations} \label{eq:s-cd-transverse}
	\begin{align}
	S_{1/2,s}^x&= \pm \frac{1}{2\sqrt2} \Big[
	\big((\cos\theta+\sin\theta)c^\dagger_s-(-1)^s(\cos\theta-\sin\theta)d^\dagger_s \big) t_{\mp,s} +\big((-1)^s(\cos\theta-\sin\theta)c^\dagger_s+(\cos\theta+\sin\theta)d^\dagger_s\big)t_{\pm,s}
	+\hc\Big], \\
	S_{1/2,s}^y&=\frac{1}{2\sqrt2}\Big[
	-\iu\big((\cos\theta+\sin\theta)c^\dagger_s-(-1)^s(\cos\theta-\sin\theta)d^\dagger_s\big)t_{\mp,s} +\iu\big((-1)^s (\cos\theta-\sin\theta) c^\dagger_s+(\cos\theta+\sin\theta) d^\dagger_s \big)t_{\pm,s}
	+\hc\Big],
\end{align}
\end{subequations}
and further
\begin{equation} \label{eq:s-cd-longitudinal}
	S_{1/2,s}^z=\frac{1}{2} \Big[
	\pm \sin2\theta(c^\dagger_s c_s-d^\dagger_s d_s)  \mp (-1)^s \cos2\theta (c^\dagger_s d_s + d^\dagger_s c_s)
	+ t_{+,s}^\dagger t_{+,s} - t_{-,s}^\dagger t_{-,s} \Big].
\end{equation}

\subsection{Condensation of $c,d$-bosons}

We now consider the system to be in the reference state given in \eqref{eq:psi-a-b}, where we leave $\theta$ as a free parameter for now. This implies that the $c$-boson has condensed on $A$-type dimers, and the $d$-boson on $B$-type dimers.

To this end, we use the constraint \eqref{eq:constraint-cd} to perform a (generalized) Holstein-Primakoff transformation, i.e.~we replace
\begin{equation} \label{eq:c-d-condense}
	c_A,c_A^\dagger \to  \sqrt{1- d^\dagger_A d_A - t_{+,A}^\dagger t_{+,A} - t_{-,A}^\dagger t_{-,A}} \quad \text{and} \quad d_B,d_B^\dagger \to  \sqrt{1- c^\dagger_B c_B - t_{+,B}^\dagger t_{+,B} - t_{-,B}^\dagger t_{-,B}}.
\end{equation}
We now insert Eq.~\eqref{eq:c-d-condense} in the expressions for the spin operators in Eqs.~\eqref{eq:s-cd-transverse} and \eqref{eq:s-cd-longitudinal}.
Expanding the square root, the Hamiltonian can be organized into $n$-boson pieces $H^{(n)}$ as
\begin{equation} \label{eq:h-schematic}
	H = E^{(0)} + H^{(1)} + H^{(2)} + \dots
\end{equation}
In the harmonic approximation, we drop all contributions with $n > 2$, which allows us to focus only on a small number of terms upon expanding the square root:
For interactions between different dimers, the transverse spin components are needed only to linear order, while the longitudinal components are needed through quadratic order.
Explicitly, on even dimers,
\begin{subequations} \label{eq:s-alpha-expanded-even}
\begin{align}
	S_{1/2,A}^x&  \simeq \pm \frac{1}{2\sqrt2}\left[
	(\cos\theta+\sin\theta)t_{\mp,A}+(\cos\theta-\sin\theta)t_{\pm,A}+\hc\right],\\
	S_{1/2,A}^y&\simeq\frac{1}{2\sqrt2}\left[
	-\iu(\cos\theta+\sin\theta)t_{\mp,A}+\iu(\cos\theta-\sin\theta)t_{\pm,A}+\hc\right],\\
	S_{1/2,A}^z&\simeq \pm\left(\frac{\sin2\theta}{2}
	-\frac{\cos2\theta}{2}(d_A+d_A^\dagger)-\sin2\theta\,d_A^\dagger d_A\right)
	+\frac{1\mp\sin2\theta}{2}t_{+,A}^\dagger t_{+,A}
	-\frac{1\pm\sin2\theta}{2}t_{-,A}^\dagger t_{-,A}
\end{align}\end{subequations}
On odd dimers,
\begin{subequations} \label{eq:s-alpha-expanded-odd}
	\begin{align}
	S_{1/2,B}^x&\simeq\pm\frac{1}{2\sqrt2}\left[
	(\cos\theta-\sin\theta)t_{\mp,B}+(\cos\theta+\sin\theta)t_{\pm,B}+\hc\right],\\
	S_{1/2,B}^y&\simeq\frac{1}{2\sqrt2}\left[
	-\iu(\cos\theta-\sin\theta)t_{\mp,B}+\iu(\cos\theta+\sin\theta)t_{\pm,B}+\hc\right],\\
	S_{1/2,B}^z&\simeq\mp\left(\frac{\sin2\theta}{2}
	-\frac{\cos2\theta}{2}(c_B+c_B^\dagger)-\sin2\theta\,c_B^\dagger c_B\right)
	+\frac{1\pm\sin2\theta}{2}t_{+,B}^\dagger t_{+,B}
	-\frac{1\mp\sin2\theta}{2}t_{-,B}^\dagger t_{-,B}.
\end{align}
\end{subequations}

\subsection{Mean-field ground states: energy minimization}

We now insert \eqref{eq:s-alpha-expanded-even} and \eqref{eq:s-alpha-expanded-odd} into the Hamiltonian, producing the expansion of the form \eqref{eq:h-schematic}.
The 0-boson piece then corresponds to the classical ground-state energy, given by
\begin{equation}
	E_0 /N_\uc
	= -\frac{\sumjj}{2}\sin^2 2\theta
	-J_\perp\left(\frac{1}{2}+\cos 2\theta\right) \label{eq:e0}
\end{equation}
where we have defined $
	\sumjj = 4 J_1 - J_2^{(1)} - J_2^{\prime(1)} - J_2^{(2)} - J_2^{\prime(2)}$.
Demanding stationarity of $E_0/N_\uc$ with respect to $\theta$ leads to $\sin 2 \theta \left(J_\perp - \sumjj \cos 2 \theta \right) \overset{!}{=} 0$
which always has the trivial solution $\theta = 0$.
For $0 \leq J_\perp < \sumjj$, a second solution exists, $\cos 2 \theta = J_\perp/ \sumjj$,
which has a lower energy than $\theta = 0$ for $J_\perp < \sumjj$.
Consequently, we find that there is a continuous quantum phase transition at $J_{c,\perp} = \sumjj$, between the paramagnetic dimer phase with $\theta = 0$ and a magnetically ordered state with a finite staggered magnetization along the $\hat{z}$ axis, which is readily evaluated from $\langle S^z_{l,s} \rangle$ in Eqs.~\eqref{eq:s-alpha-expanded-even} and \eqref{eq:s-alpha-expanded-odd} using $\sin 2\theta = \sqrt{1-J_\perp^2/\sumjj^2}$.

\subsection{Cancellation of linear terms}

We note that owing to the collinearity of the ansatz, which preserves a residual $\Uone$ symmetry of spin rotations around the $\hat{z}$-axis, generated by $\sum_{s=A,B}\sum_{\bvec{r} \in \uc} \left( S^z_{\bvec{r},s,1} + S^z_{\bvec{r},s,2} \right)$, terms linear in $t_\pm$ or $t_\pm^\dagger$ are symmetry-forbidden.
However, for arbitrary $\theta$, the expansion yields linear terms which contain the $c$ or $d$ boson, respectively,
\begin{equation}
	H^{(1)} =\frac{\sin2\theta}{2}\left(\sumjj \cos2\theta-J_\perp\right)
	\sum_{\bvec{r}\in\uc}\left(d_{\bvec{r},A}+d_{\bvec{r},A}^\dagger+c_{\bvec{r},B}+c_{\bvec{r},B}^\dagger\right).
\end{equation}
It is readily verified that $H^{(1)} \equiv 0$ whenever the stationarity condition for $\theta$ is satisfied, i.e. in both the magnetically ordered phase and in the quantum dimer paramagnet.

\subsection{Harmonic theory for quasiparticle excitations in the ordered phase}

We now consider the harmonic contribution to the Hamiltonian $H^{(2)}= H^{(2)}_\mathrm{L} + H^{(2)}_\mathrm{T}$, which can be divided into a longitudinal sector which contains only the $c,d$-bosons, and a transverse sector for the $t_+,t_-$-modes.
Explicitly, we have
\begin{align} \label{eq:h-l-orig}
	H_\mathrm{L}^{(2)}
	&=\left(\sumjj\sin^2 2\theta+J_\perp\cos2\theta\right)
	\sum_{\bvec{r}\in\uc}\left(d_{\bvec{r},A}^\dagger d_{\bvec{r},A}+c_{\bvec{r},B}^\dagger c_{\bvec{r},B}\right) \nonumber\\
	&\quad-\frac{J_1}{2}\cos^2 2\theta
	\sum_{\bvec{r}\in\uc}\sum_{\mu=0,\hat{x}+\hat{y},-\hat{x}+\hat{y},2\hat{y}}
	\left(d_{\bvec{r}+\mu,A}+d_{\bvec{r}+\mu,A}^\dagger\right)
	\left(c_{\bvec{r},B}+c_{\bvec{r},B}^\dagger\right) \nonumber\\
	&\quad+\frac{J_2^{(1)}  + J_2^{(2)} }{4}\cos^2 2\theta\sum_{\bvec{r}\in\uc}\Big[
	\left(d_{\bvec{r},A}+d_{\bvec{r},A}^\dagger\right)
	\left(d_{\bvec{r}+\hat{x}+\hat{y},A}+d_{\bvec{r}+\hat{x}+\hat{y},A}^\dagger\right) +\left(c_{\bvec{r},B}+c_{\bvec{r},B}^\dagger\right)
	\left(c_{\bvec{r}+\hat{x}-\hat{y},B}+c_{\bvec{r}+\hat{x}-\hat{y},B}^\dagger\right)\Big] \nonumber\\
	&\quad+\frac{J_2^{\prime(1)}  + J_2^{\prime(2)} }{4}\cos^2 2\theta\sum_{\bvec{r}\in\uc}\Big[
	\left(d_{\bvec{r},A}+d_{\bvec{r},A}^\dagger\right)
	\left(d_{\bvec{r}+\hat{x}-\hat{y},A}+d_{\bvec{r}+\hat{x}-\hat{y},A}^\dagger\right) +\left(c_{\bvec{r},B}+c_{\bvec{r},B}^\dagger\right)
	\left(c_{\bvec{r}+\hat{x}+\hat{y},B}+c_{\bvec{r}+\hat{x}+\hat{y},B}^\dagger\right)\Big].
\end{align}
And similarly the transverse sector becomes
\begin{align}
	H_\mathrm{T}^{(2)} &= \sum_{\bvec{r}\in\uc}\sum_{s=A,B}\sum_{\sigma=\pm}
m_{s,\sigma}t_{\sigma,\bvec{r},s}^\dagger t_{\sigma,\bvec{r},s} + \frac{J_1\cos2\theta}{2} \sum_{\bvec{r}\in\uc}\sum_{\mu=0,\hat{x}+\hat{y},-\hat{x}+\hat{y},2\hat{y}} \sum_{\sigma=\pm} \left(t_{\sigma,\bvec{r}+\mu,A}^\dagger t_{\sigma,\bvec{r},B} +t_{\sigma,\bvec{r}+\mu,A}t_{\sigma,\bvec{r},B}^\dagger\right) \nonumber\\
&\quad + \frac{J_1}{2} \sum_{\bvec{r}\in\uc}\sum_{\mu=0,\hat{x}+\hat{y},-\hat{x}+\hat{y},2\hat{y}} \left(t_{-,\bvec{r}+\mu,A}t_{+,\bvec{r},B}+t_{+,\bvec{r}+\mu,A}t_{-,\bvec{r},B}+\hc\right) \nonumber\\
&\quad+\frac{K_1}{2}\sum_{\bvec{r}\in\uc}\Big( t_{-,\bvec{r},A}^\dagger t_{-,\bvec{r}+\hat{x}+\hat{y},A} +t_{+,\bvec{r},B}^\dagger t_{+,\bvec{r}+\hat{x}-\hat{y},B} + \hc \Big) +\frac{K_2}{2}\sum_{\bvec{r}\in\uc}\Big( t_{+,\bvec{r},A}^\dagger t_{+,\bvec{r}+\hat{x}+\hat{y},A} + t_{-,\bvec{r},B}^\dagger t_{-,\bvec{r}+\hat{x}-\hat{y},B} + \hc \Big) \nonumber\displaybreak[1]\\
&\quad+\frac{K_1'}{2}\sum_{\bvec{r}\in\uc}\Big( t_{-,\bvec{r},A}^\dagger t_{-,\bvec{r}+\hat{x}-\hat{y},A} + t_{+,\bvec{r},B}^\dagger t_{+,\bvec{r}+\hat{x}+\hat{y},B} +\hc \Big) + \frac{K_2'}{2}\sum_{\bvec{r}\in\uc}\Big( t_{+,\bvec{r},A}^\dagger t_{+,\bvec{r}+\hat{x}-\hat{y},A}  + t_{-,\bvec{r},B}^\dagger t_{-,\bvec{r}+\hat{x}+\hat{y},B} + \hc \Big) \nonumber\displaybreak[1]\\
&\quad+\frac{\left(J_2^{(1)} + J_2^{(2)}\right)\cos2\theta}{4} \sum_{\bvec{r}\in\uc}\Big( t_{-,\bvec{r},A}t_{+,\bvec{r}+\hat{x}+\hat{y},A} +t_{+,\bvec{r},A}t_{-,\bvec{r}+\hat{x}+\hat{y},A} + t_{-,\bvec{r},B}t_{+,\bvec{r}+\hat{x}-\hat{y},B} +t_{+,\bvec{r},B}t_{-,\bvec{r}+\hat{x}-\hat{y},B}+\hc\Big) \nonumber\\
&\quad+\frac{\left(J_2^{\prime(1)} + J_2^{\prime(2)}\right)\cos2\theta}{4} \sum_{\bvec{r}\in\uc}\Big( t_{-,\bvec{r},A}t_{+,\bvec{r}+\hat{x}-\hat{y},A} +t_{+,\bvec{r},A}t_{-,\bvec{r}+\hat{x}-\hat{y},A} + t_{-,\bvec{r},B}t_{+,\bvec{r}+\hat{x}+\hat{y},B} +t_{+,\bvec{r},B}t_{-,\bvec{r}+\hat{x}+\hat{y},B}+\hc\Big),
\end{align}
where we have defined
\begin{align}
	K_{1/2}&=\frac{J_2^{(1)} + J_2^{(2)}}{2}
	\pm\frac{J_2^{(1)} - J_2^{(2)}}{2}\sin2\theta  \\
	K_{1/2}'&=\frac{J_2^{\prime(1)} + J_2^{\prime(2)}}{2}
	\pm\frac{J_2^{\prime(1)} - J_2^{\prime(2)}}{2}\sin2\theta, \\
	m_{1/2}&=\frac{\sumjj \sin^2 2\theta+J_\perp(1+\cos2\theta)}{2}\mp\frac{J_2^{(1)}-J_2^{(2)}+{J_2^{\prime(1)}}-{J_2^{\prime(2)}}}{2}\sin2\theta,
\end{align}
with $m_{A,-} = m_{B,+} \equiv m_1$ and $m_{A,+} = m_{B,-} \equiv m_2$.

\subsubsection{Transverse modes}

Upon using the stationarity condition for $\theta$ and transforming to momentum space, using $t_{\sigma,i,s} = \frac{1}{\sqrt{N_\uc}} \sum_{\bvec{k}} \eu^{\iu \bvec{k} \cdot \bvec{r}_i} t_{\sigma,\bvec{k},s}$, we arrive at
\begin{align} \label{eq:h-t-kspace}
H_\mathrm{T}^{(2)} &=\sum_{\bvec{k}\in\bz}\Big[
A_1(\bvec{k})t_{-,\bvec{k},A}^\dagger t_{-,\bvec{k},A} +A_2(\bvec{k})t_{+,\bvec{k},A}^\dagger t_{+,\bvec{k},A} +B_1(\bvec{k})t_{+,\bvec{k},B}^\dagger t_{+,\bvec{k},B} +B_2(\bvec{k})t_{-,\bvec{k},B}^\dagger t_{-,\bvec{k},B}\Big] \nonumber\\
&\quad+\frac{J_1J_\perp}{2\sumjj} \sum_{\bvec{k}\in\bz}\sum_{\sigma=\pm} \Big[f^\ast(\bvec{k})t_{\sigma,\bvec{k},A}^\dagger t_{\sigma,\bvec{k},B} +\hc\Big] +\frac{J_1}{2}\sum_{\bvec{k}\in\bz}\Big[ f^\ast(\bvec{k})\left( t_{-,-\bvec{k},A}t_{+,\bvec{k},B} +t_{+,-\bvec{k},A}t_{-,\bvec{k},B}\right) +\hc\Big] \nonumber\\
&\quad+\frac{\left( J_2^{(1)}  + J_2^{(2)} \right)  J_\perp}{2\sumjj} \sum_{\bvec{k}\in\bz}\Big[ \cos\big(\bvec{k}\cdot(\hat{x}+\hat{y})\big)t_{-,-\bvec{k},A}t_{+,\bvec{k},A}  +\cos\big(\bvec{k}\cdot(\hat{x}-\hat{y})\big)t_{-,-\bvec{k},B}t_{+,\bvec{k},B} +\hc\Big] \nonumber\\
&\quad+\frac{\left( J_2^{\prime(1)}  + J_2^{\prime(2)} \right) J_\perp}{2\sumjj} \sum_{\bvec{k}\in\bz}\Big[ \cos\big(\bvec{k}\cdot(\hat{x}-\hat{y})\big)t_{-,-\bvec{k},A}t_{+,\bvec{k},A}  +\cos\big(\bvec{k}\cdot(\hat{x}+\hat{y})\big)t_{-,-\bvec{k},B}t_{+,\bvec{k},B} +\hc\Big],
\end{align}
where we have introduced $f(\bvec{k}) = 1 + \eu^{\iu (k_x + k_y)} + \eu^{\iu (-k_x + k_y)} + \eu^{2 \iu k_y}$ and
\begin{multline}
	A_l(\bvec{k})=m_l+K_l\cos\big(\bvec{k}\cdot(\hat{x}+\hat{y})\big)
	+K_l'\cos\big(\bvec{k}\cdot(\hat{x}-\hat{y})\big) \\ \text{and} \quad
	B_l(\bvec{k})=m_l+K_l\cos\big(\bvec{k}\cdot(\hat{x}-\hat{y})\big)
	+K_l'\cos\big(\bvec{k}\cdot(\hat{x}+\hat{y})\big).
\end{multline}
Crucially, one observes that \eqref{eq:h-t-kspace} splits into two chiral sectors: defining
\begin{equation}
	\uvec{\Psi}_{-,\bvec{k}}
	=\left(t_{-,\bvec{k},A},t_{-,\bvec{k},B},t_{+,-\bvec{k},A}^\dagger,t_{+,-\bvec{k},B}^\dagger\right)^\top
	\quad \text{and} \quad
	\uvec{\Psi}_{+,\bvec{k}}
	=\left(t_{+,\bvec{k},A},t_{+,\bvec{k},B},t_{-,-\bvec{k},A}^\dagger,t_{-,-\bvec{k},B}^\dagger\right)^\top,
\end{equation}
the Hamiltonian can be written as
\begin{equation}
	H_\mathrm{T}^{(2)}=\frac{1}{2}\sum_{\bvec{k}\in\bz}\sum_{\chi=\pm}
	\uvec{\Psi}_{\chi,\bvec{k}}^\dagger
	\umat{H}_{\mathrm{T},\chi}(\bvec{k})
	\uvec{\Psi}_{\chi,\bvec{k}}
\end{equation}
with the $4\times 4$ blocks
\begin{equation} \label{eq:tblock}
	\umat{H}_{\mathrm{T},+} = \left(\begin{smallmatrix}
		A_2(\bvec{k})
		& \frac{J_1J_\perp}{2\sumjj}f^\ast(\bvec{k})
		& \frac{J_\perp}{2\sumjj}g_A(\bvec{k})
		& \frac{J_1}{2}f^\ast(\bvec{k}) \\[6pt]
		\frac{J_1J_\perp}{2\sumjj}f(\bvec{k})
		& B_1(\bvec{k})
		& \frac{J_1}{2}f(\bvec{k})
		& \frac{J_\perp}{2\sumjj}g_B(\bvec{k}) \\[6pt]
		\frac{J_\perp}{2\sumjj}g_A(\bvec{k})
		& \frac{J_1}{2}f^\ast(\bvec{k})
		& A_1(-\bvec{k})
		& \frac{J_1J_\perp}{2\sumjj}f^\ast(\bvec{k}) \\[6pt]
		\frac{J_1}{2}f(\bvec{k})
		& \frac{J_\perp}{2\sumjj}g_B(\bvec{k})
		& \frac{J_1J_\perp}{2\sumjj}f(\bvec{k})
		& B_2(-\bvec{k})
	\end{smallmatrix} \right)
	\text{ and }
	\umat{H}_{\mathrm{T},-} = \left(\begin{smallmatrix}
		A_1(\bvec{k})
		& \frac{J_1J_\perp}{2\sumjj}f^\ast(\bvec{k})
		& \frac{J_\perp}{2\sumjj}g_A(\bvec{k})
		& \frac{J_1}{2}f^\ast(\bvec{k}) \\[6pt]
		\frac{J_1J_\perp}{2\sumjj}f(\bvec{k})
		& B_2(\bvec{k})
		& \frac{J_1}{2}f(\bvec{k})
		& \frac{J_\perp}{2\sumjj}g_B(\bvec{k}) \\[6pt]
		\frac{J_\perp}{2\sumjj}g_A(\bvec{k})
		& \frac{J_1}{2}f^\ast(\bvec{k})
		& A_2(-\bvec{k})
		& \frac{J_1J_\perp}{2\sumjj}f^\ast(\bvec{k}) \\[6pt]
		\frac{J_1}{2}f(\bvec{k})
		& \frac{J_\perp}{2\sumjj}g_B(\bvec{k})
		& \frac{J_1J_\perp}{2\sumjj}f(\bvec{k})
		& B_1(-\bvec{k})
	\end{smallmatrix}\right),
\end{equation}
where we have defined
\begin{equation} \label{eq:defin-ga-gab}
	g_{A/B}(\bvec{k})
	=\left(J_2^{(1)}  + J_2^{(2)} \right) \cos\big(\bvec{k}\cdot(\hat{x}\pm \hat{y})\big)	 +\left(J_2^{\prime(1)}  + J_2^{\prime (2)} \right) \cos\big(\bvec{k}\cdot(\hat{x} \mp \hat{y})\big)
\end{equation}
The eigenmodes of the two decoupled chiral sectors are found by performing a bosonic Bogoliubov transformation.
This implies that the spectrum is given by the positive eigenvalues of $\umat{\Sigma} \umat{H}$ where $\umat{\Sigma} = \diag(1,1,-1,-1)$.

In the AB-stacking geometry discussed in the main text, we consider $J_2^{(1)} =  J_2^{\prime(2)} \equiv J_2$ and $J_2^{(2)} =  J_2^{\prime(1)} \equiv 0$. Then, $K_1 = K_2' = J_2 (1+\sin 2\theta)/2$ and $K_2 = K_1' = J_2 (1-\sin 2\theta)/2$ and $m_1 = m_2 \equiv m$, and we observe that
\begin{equation}
	A_2(\bvec{k}) - A_1(\bvec{k}) =  J_2 \sin 2 \theta \left[\cos(k_x - k_y) - \cos (k_x + k_y) \right] \equiv J_2 \gamma \times 2 \sin k_x \sin k_y,
\end{equation}
where we defined $\gamma \equiv \sin 2 \theta \equiv \sqrt{1-J_\perp^2/\sumjj^2}$ and similarly
\begin{equation}
	B_2(\bvec{k}) - B_1(\bvec{k}) =  - J_2 \gamma  \times 2 \sin k_x \sin k_y,
\end{equation}
so that the positive- and negative-chirality transverse mode Hamiltonians differ by
\begin{equation}
	\umat{H}_{\mathrm{T},+} - \umat{H}_{\mathrm{T},-} = \umat{\Sigma}  J_2 \gamma \times 2 \sin k_x \sin k_y.
\end{equation}
Hence, the eigenvalues of $\umat{\Sigma} \umat{H}_{\mathrm{T},+}$ and $\umat{\Sigma} \umat{H}_{\mathrm{T},-}$ differ by a $\bvec{k}$-dependent function, which corresponds to the amplitude of the altermagnetic splitting multiplied with a $d_{xy}$-wave form factor,
\begin{equation} \label{eq:altersplit-exact}
	\varepsilon^{(n)}_{+}(\bvec{k}) - \varepsilon^{(n)}_{-}(\bvec{k}) =  \gamma J_2 \times 2\sin k_x \sin k_y.
\end{equation}

\subsubsection{Longitudinal modes}

Using the stationarity conditions in Eq.~\eqref{eq:h-l-orig} and Fourier-transforming, we obtain
\begin{align}
	H_\mathrm{L}^{(2)} &=\sum_{\bvec{k}\in\bz}\Bigg\{ \left[\sumjj+\frac{1}{2} \left(\frac{J_\perp}{\sumjj}\right)^2g_A(\bvec{k})\right] d_{\bvec{k},A}^\dagger d_{\bvec{k},A} + \left[\sumjj +\frac{1}{2} \left(\frac{J_\perp}{\sumjj}\right)^2g_B(\bvec{k})\right] c_{\bvec{k},B}^\dagger c_{\bvec{k},B} \nonumber\\
	&\qquad-\frac{J_1}{2} \left(\frac{J_\perp}{\sumjj}\right)^2 \Big[ f^\ast(\bvec{k})\left( d_{\bvec{k},A}^\dagger c_{\bvec{k},B} +d_{-\bvec{k},A}c_{\bvec{k},B} \right)+\hc\Big] + \frac{1}{4} \left(\frac{J_\perp}{\sumjj}\right)^2 \Big[ g_A(\bvec{k})d_{-\bvec{k},A}d_{\bvec{k},A} +g_B(\bvec{k})c_{-\bvec{k},B}c_{\bvec{k},B} +\hc\Big] \Bigg\}.
\end{align}
Defining the Nambu spinor $\uvec{\Phi}_{\mathrm{L},\bvec{k}} =\left(d_{\bvec{k},A},c_{\bvec{k},B},d_{-\bvec{k},A}^\dagger,c_{-\bvec{k},B}^\dagger\right)^\top$, the Bogoliubov-de-Gennes Hamiltonian can be written as (up to constants)
\begin{equation} \label{eq:tlongitudinal}
	H_\mathrm{L}^{(2)}=\frac{1}{2}\sum_{\bvec{k}\in\bz}
	\uvec{\Phi}_{\mathrm{L},\bvec{k}}^\dagger
	\umat{H}_{\mathrm{L}}(\bvec{k})
	\uvec{\Phi}_{\mathrm{L},\bvec{k}},
\text{ with } 
\umat{H}_{\mathrm{L}}(\bvec{k}) =\sumjj \mathds{1}_{4\times 4} +\frac{1}{2}\left(\frac{J_\perp}{\sumjj}\right)^2
\left(\begin{smallmatrix}
g_A(\bvec{k})& -J_1f^\ast(\bvec{k}) & g_A(\bvec{k}) & -J_1f^\ast(\bvec{k}) \\
-J_1f(\bvec{k}) & g_B(\bvec{k}) & -J_1f(\bvec{k})
& g_B(\bvec{k}) \\
g_A(\bvec{k}) & -J_1f^\ast(\bvec{k}) & g_A(\bvec{k}) & -J_1f^\ast(\bvec{k}) \\
-J_1f(\bvec{k}) & g_B(\bvec{k}) & -J_1f(\bvec{k}) & g_B(\bvec{k})
\end{smallmatrix}\right).
\end{equation}
As above, the dispersion of the two longitudinal modes is found by diagonalizing $\umat{\Sigma} \umat{H}$ where $\umat{\Sigma} = \diag(1,1,-1,-1)$.

\subsection{Harmonic theory for triplons in the dimer paramagnet}

For $J_\perp>\sumjj$, $\theta = 0$ is the only stationary configuration, corresponding to the paramagnetic phase.
In bond-operator theory, this corresponds to condensing only the $s$-boson on each interlayer dimer, resulting in the spin operators
\begin{equation} \label{eq:s1-triplon}
	S_{1/2}^\alpha \approx \pm \frac{1}{2} \left(  t_\alpha + t_\alpha^\dagger  \right)
\end{equation}
Here, we have dropped the $\epsilon^{\alpha \beta \gamma} t_\beta^\dagger t_\gamma$ pieces because they will not contribute at the harmonic level, except if both spins belong to the same dimer: for these interlayer interactions, we use the exact form derived in Eq.~\eqref{eq:exact-interlayer} and replace $s^\dagger s = 1 - \sum_\alpha t_\alpha^\dagger t_\alpha$ to arrive at
\begin{equation}
	\vec{S}_1 \cdot \vec{S}_2 = -\frac{3 }{4} +  \sum_\alpha t_\alpha^\dagger t_\alpha.
\end{equation}
For intralayer interactions between different dimers, the interaction takes the same form in both layers,
\begin{equation}
	\vec{S}_{1,\bvec{r}} \cdot \vec{S}_{1,\bvec{r}'} = \vec{S}_{2,\bvec{r}} \cdot \vec{S}_{2,\bvec{r}'}
	= \frac{1}{4} \sum_\alpha \left(
	t_{\alpha,\bvec{r}}t_{\alpha,\bvec{r}'}
	+t_{\alpha,\bvec{r}}^\dagger t_{\alpha,\bvec{r}'}+\hc\right)
\end{equation}
Note that the different components $\alpha=x,y,z$ do not mix as the ground state preserves the model's $\SUtwo$-symmetry. Using $\uvec{t} = (t_x,t_y,t_z)^\top$, the Hamiltonian can be written in a manifestly symmetric way as
\begin{align} \label{eq:h-singlet-real}
	H^{(2)}
	&=J_\perp \sum_{\bvec{r}\in\uc}\sum_{s=A,B}
	\uvec{t}_{\bvec{r},s}^\dagger\cdot\uvec{t}_{\bvec{r},s} + \frac{J_1}{2}\sum_{\bvec{r}\in\uc}
	\sum_{\mu=0,\hat{x}+\hat{y},-\hat{x}+\hat{y},2\hat{y}}\Big(
	\uvec{t}_{\bvec{r}+\mu,A}\cdot\uvec{t}_{\bvec{r},B} +\uvec{t}_{\bvec{r}+\mu,A}^\dagger\cdot\uvec{t}_{\bvec{r},B} +\hc\Big) \nonumber\\
	&\quad+\frac{1}{4}\left(J_2^{(1)}+J_2^{(2)}\right)\sum_{\bvec{r}\in\uc}\Big( \uvec{t}_{\bvec{r},A}\cdot\uvec{t}_{\bvec{r}+\hat{x}+\hat{y},A} +\uvec{t}_{\bvec{r},A}^\dagger\cdot\uvec{t}_{\bvec{r}+\hat{x}+\hat{y},A} 	+\uvec{t}_{\bvec{r},B}\cdot\uvec{t}_{\bvec{r}+\hat{x}-\hat{y},B}
	+\uvec{t}_{\bvec{r},B}^\dagger\cdot\uvec{t}_{\bvec{r}+\hat{x}-\hat{y},B}
	+\hc\Big) \nonumber\\
	&\quad+\frac{1}{4}\left(J_2^{\prime(1)}+J_2^{\prime(2)}\right)\sum_{\bvec{r}\in\uc}\Big( \uvec{t}_{\bvec{r},A}\cdot\uvec{t}_{\bvec{r}+\hat{x}-\hat{y},A} +\uvec{t}_{\bvec{r},A}^\dagger\cdot\uvec{t}_{\bvec{r}+\hat{x}-\hat{y},A}	 +\uvec{t}_{\bvec{r},B}\cdot\uvec{t}_{\bvec{r}+\hat{x}+\hat{y},B} +\uvec{t}_{\bvec{r},B}^\dagger\cdot\uvec{t}_{\bvec{r}+\hat{x}+\hat{y},B} +\hc\Big).
\end{align}
In momentum space, this reads
\begin{align}
	H^{(2)}
	&=\frac{J_1}{2}\sum_{\bvec{k}\in\bz}\Big[
	f^\ast(\bvec{k})\left( \uvec{t}_{-\bvec{k},A}\cdot\uvec{t}_{\bvec{k},B} +\uvec{t}_{\bvec{k},A}^\dagger\cdot\uvec{t}_{\bvec{k},B}\right) +\hc\Big] + \frac{1}{4} \sum_{\bvec{k}\in\bz}\sum_{s=A,B}
	g_s(\bvec{k})\Big[ \left(\uvec{t}_{-\bvec{k},s}\cdot\uvec{t}_{\bvec{k},s}+\hc\right) + 2\uvec{t}_{\bvec{k},s}^\dagger\cdot\uvec{t}_{\bvec{k},s}\Big] \nonumber\\
	&\quad+J_\perp \sum_{\bvec{k}\in\bz}\sum_{s=A,B}
	\uvec{t}_{\bvec{k},s}^\dagger\cdot\uvec{t}_{\bvec{k},s},
\end{align}
where we use the functions $g_{A}(\bvec{k})$ and $g_{B}(\bvec{k})$ as defined in Eq.~\eqref{eq:defin-ga-gab}.
Defining the spinor
\begin{equation} \label{eq:nambu-dimer}
	\underline{\Phi}_{\alpha,\bvec{k}}
	=\left(t_{\alpha,\bvec{k},A},t_{\alpha,\bvec{k},B},t_{\alpha,-\bvec{k},A}^\dagger,t_{\alpha,-\bvec{k},B}^\dagger\right)^\top,
\end{equation}
the quadratic Hamiltonian is then written as (up to a constant)
\begin{equation} \label{eq:bdg-singlet}
	H^{(2)}=\frac{1}{2}\sum_{\bvec{k}\in\bz}\sum_{\alpha=x,y,z}
	\underline{\Phi}_{\alpha,\bvec{k}}^\dagger
	\underline{\underline{H}}_{\bvec{k}}^{\mathrm{BdG,dim}}
	\underline{\Phi}_{\alpha,\bvec{k}} \text{ with }
	\umat{H}_{\bvec{k}}^{\mathrm{BdG,dim}}
	=\left(\begin{smallmatrix}
		J_\perp+\frac12g_A(\bvec{k}) & \frac{J_1}{2}f^\ast(\bvec{k}) & \frac12g_A(\bvec{k}) & \frac{J_1}{2}f^\ast(\bvec{k}) \\
		\frac{J_1}{2}f(\bvec{k}) & J_\perp+\frac12g_B(\bvec{k}) & \frac{J_1}{2}f(\bvec{k}) & \frac12g_B(\bvec{k}) \\
		\frac12g_A(\bvec{k}) & \frac{J_1}{2}f^\ast(\bvec{k}) & J_\perp+\frac12g_A(-\bvec{k}) & \frac{J_1}{2}f^\ast(\bvec{k}) \\
		\frac{J_1}{2}f(\bvec{k}) & \frac12g_B(\bvec{k}) & \frac{J_1}{2}f(\bvec{k}) & J_\perp+\frac12g_B(-\bvec{k})
	\end{smallmatrix}\right).
\end{equation}
The physical excitation energies follow as the positive-frequency eigenvalues of $\umat{\Sigma} \umat{H}_\bvec{k}$.

\subsection{Unfolding of quasiparticle bands for AB stacking}

While the above calculation for general bilayer checkerboard stacking geometries has to proceed with a two-dimer unit cell, the particular case of the AB stacking exhibits a symmetry of joint primitive lattice translations (e.g.~along $\hat{x}$) and interlayer exchange, $P_{12} T_{\hat{x}}$, which is preserved in both dimer paramagnet and ordered (altermagnetic) phases.
This implies that spectra can be ``unfolded'' from the reduced (magnetic) Brillouin zone to the square lattice's Brillouin zone $[-\pi,\pi] \times [-\pi,\pi]$.
To do so, we assign each dispersion branch in the reduced zone a symmetry eigenvalue under $P_{12} T_{\hat{x}}$.
To this end, we use that $P_{12} T_{\hat{x}}$ exchanges both layer and sublattice indices of the spin operators, e.g.~$\vec{S}_{1,A} \to \vec{S}_{2,B}$, and then use the expressions of spin operators on top of the respective vacua in Eqs.~\eqref{eq:s-alpha-expanded-even},~\eqref{eq:s-alpha-expanded-odd} and \eqref{eq:s1-triplon} to read off the intra-unit cell transformation behavior of triplon operators.
These are then combined with Bloch phase factors generated by $T_{\hat{x}}$ to determine the matrix $\umat{M}$ that implements $P_{12} T_{\hat{x}}$ on the respective Nambu spinors as $\uvec{\Phi}_{\bvec{k}} \to \eu^{\iu \varphi_{\bvec{k}}} \umat{M}_{\bvec{k}} \uvec{\Phi}_{\bvec{k}}$, where $\varphi_{\bvec{k}}$ is a wavevector-dependent phase factor.

For a given positive-frequency eigenmode $\omega_{\bvec{k}}$ of $\umat{\Sigma} \umat{H}$ with eigenvector $\uvec{u}_\bvec{k}$, we then determine its symmetry character $\xi$ as
\begin{equation}
	\xi = \frac{\uvec{u}_{\bvec{k}}^\dagger \umat{M}_{\bvec{k}} \uvec{u}_{\bvec{k}}}{\uvec{u}_{\bvec{k}}^\dagger \uvec{u}_{\bvec{k}}}.
\end{equation}
Note that a numerical evaluation of the right-hand side becomes ill-behaved whenever the bands are degenerate (and eigenvectors with different symmetry characters mix) -- however, as we are interested only in determining the unfolded dispersion (and not the corresponding wavefunctions), this is inconsequential.

As we evaluate the dynamical susceptibility in the layer-odd channel $S^\alpha_{\bvec{k},1} - S^\alpha_{\bvec{k},2}$, which under $P_{12} T_{\hat{x}}$ transforms with eigenvalue $\eu^{\iu k_x} (-1)$, we choose the ($\xi=-1$)-branch across the entire Brillouin zone.

\subsubsection{Dimer paramagnet}

In the dimer paramagnet, under translations we have $T_{\hat{x}}: t_{\alpha,\bvec{k},A} \to \eu^{\iu \bvec{k} \cdot (\hat{x} - \hat{y})}t_{\alpha,\bvec{k},B}$ and $t_{\alpha,\bvec{k},B} \to \eu^{\iu \bvec{k} \cdot (\hat{x} + \hat{y})}t_{\alpha,\bvec{k},A}$.
Further note that Eq.~\eqref{eq:s1-triplon} implies that $P_{12}: t_{\alpha,\bvec{k},s} \to - t_{\alpha,\bvec{k},s}$, so that the symmetry operation acts on the Nambu spinor in \eqref{eq:nambu-dimer} as
\begin{equation}
	P_{12} T_{\hat{x}}: \underline{\Phi}_{\alpha,\bvec{k}} \to \underbrace{\left[- \mathds{1}_{2\times 2 } \otimes \begin{pmatrix}
		0 & \eu^{\iu (k_x - k_y)} \\ \eu^{\iu (k_x + k_y)} & 0
	\end{pmatrix} \right]}_{=\eu^{\iu k_x}\umat{M}_{\bvec{k}}} \underline{\Phi}_{\alpha,\bvec{k}}.
\end{equation}
Note that $\eu^{\iu k_x} \umat{M}_{\bvec{k}}$ has two doubly degenerate eigenvalues of the form $\xi \eu^{\iu k_x}$ with $\xi = \pm 1$, which can be used to distinguish the two branches.

\subsubsection{Ordered (altermagnetic) phase}

Using Eqs.~\eqref{eq:s-alpha-expanded-even} and \eqref{eq:s-alpha-expanded-odd}, we find the symmetry action
\begin{equation}
	P_{12} T_{\hat{x}}: \begin{pmatrix}
		t_{\pm,\bvec{k},A} \\
		t_{\pm,\bvec{k},B} \\
		c_{\bvec{k},B} \\
		d_{\bvec{k},A} \\
	\end{pmatrix} \to \begin{pmatrix}
		-\eu^{\iu \bvec{k} \cdot (\hat{x}-\hat{y}) }t_{\pm,\bvec{k},B} \\
		- \eu^{\iu \bvec{k} \cdot (\hat{x}+\hat{y}) } t_{\pm,\bvec{k},A} \\
		\eu^{\iu \bvec{k} \cdot (\hat{x}+\hat{y}) } d_{\bvec{k},A} \\
		\eu^{\iu \bvec{k} \cdot (\hat{x}-\hat{y}) } c_{\bvec{k},B} \\
		\end{pmatrix}.
\end{equation}
This allows us to construct matrix representations of $T_{\hat{x}} P_{12}$ and proceed as above for the BdG Hamiltonians in Eqs.~\eqref{eq:tblock} and \eqref{eq:tlongitudinal}.

\subsection{Altermagnetic splitting}

Here we show that the quantity $\wsplit$ defined in Eq.~\eqsplitting~of the main text reduces to the difference of magnon branches with positive and negative chirality; this applies generically to a clean $d$-wave altermagnet.
To this end, we consider the transverse dynamical spin susceptibilities $\chi_{\pm \mp}(t,\bvec{r}_i-\bvec{r}_j) = \iu \Theta(t) \langle [S^\pm_i(t),S^\mp_j(0)] \rangle$ and write their imaginary parts in the Lehmann representation at $T=0$ temperature and for positive frequencies $\omega >0$ as
\begin{equation} \label{eq:chi-lehmann}
	\chi''_{\pm \mp}(\bvec{k},\omega) = \pi \sum_\mu |\langle 0 | S^\pm_{\bvec{k}} | \mu \rangle|^2 \delta(\omega - (E_\mu - E_0)).
\end{equation}
While written for a single-layer system, Eq.~\eqref{eq:chi-lehmann} can be straightforwardly understood as the $k_z = \pi$ component of the dynamical spin susceptibility as introduced in the main text.

In the harmonic approximation, the sum extends over 1-magnon states with a definite magnon chirality (i.e.~quantum numbers under $S^z_\mathrm{tot}$) 
\begin{equation}
	\chi''_{+- }(\bvec{k},\omega) = Z_{-}(\bvec{k}) \delta(\omega - \varepsilon_-(\bvec{k})) \quad \text{and} \quad \chi''_{-+}(\bvec{k},\omega) = Z_{+}(\bvec{k}) \delta(\omega - \varepsilon_+(\bvec{k})),
\end{equation}
where $Z_{\pm}$ are the residues of magnon branches with chirality $m^z = \pm 1$.
Further note that  $[S^+_\bvec{q},S^-_{-\bvec{q}}] = 2 N^{-1} \sum_i S^z_i$ yields the sum rule
\begin{equation}
	\int_{-\infty}^\infty \du \omega \, \chi''_{+-}({\bvec{k},\omega}) = \int_{0}^\infty \du \omega \, \left( \chi''_{+-}({\bvec{k},\omega}) - \chi''_{-+}(-\bvec{k},\omega) \right) = \frac{2\pi}{N}\langle S^z_\mathrm{tot} \rangle \equiv 0.
\end{equation}
Together with inversion symmetry, the sum rule implies that the residues satisfy $Z_-(\bvec{k}) = Z_+(\bvec{k}) \equiv Z(\bvec{k})$.
We now evaluate the numerator of Eq.~\eqsplitting,
\begin{equation}
	\int_0^\infty \du \omega \, \omega \chi''_\mathrm{ch.}(\bvec{k},\omega) = \int_0^\infty \du \omega \, \omega \left( \chi''_{+-}(\bvec{k},\omega) - \chi''_{-+}(\bvec{k},\omega) \right) = Z(\bvec{k}) \left( \varepsilon_-(\bvec{k}) -  \varepsilon_+(\bvec{k}) \right).
\end{equation}
We thus obtain
\begin{align}
	\frac{1}{N} \sum_{\bvec{k}} \left( 2 \sin k_x \sin k_y \right) \times \frac{2 \int_0^\infty \du \omega \, \omega \chi''_\mathrm{ch.}(\bvec{k},\omega)}{\int_0^\infty \du \omega \left(\chi''_{+-}(\bvec{k},\omega) + \chi''_{-+}(\bvec{k},\omega) \right) } &= \frac{1}{N} \sum_{\bvec{k}} 2 \sin k_x \sin k_y\left(\varepsilon_-(\bvec{k}) -  \varepsilon_+(\bvec{k})\right) \\
	&= - \gamma J_2 \underbrace{\frac{1}{N} \sum_{\bvec{k}} \left( 2 \sin k_x \sin k_y \right) ^2}_{=1},
\end{align}
where we have used the difference of positive- and negative-chirality dispersions as given in Eq.~\eqref{eq:altersplit-exact}.
We hence find that the altermagnetic splitting $\wsplit = |\gamma J_2|$ is precisely the amplitude which multiplies the $d$-wave lattice harmonic in Eq.~\eqref{eq:altersplit-exact}.

\subsection{Bond operators beyond the harmonic approximation}

In this paper, we employ bond-operator theory at the linearized (harmonic) level of independent bosons. In the literature, numerous ways have been proposed in order to quantitatively improve this approximation. Not unlike spin-wave theory, one can generate series expansions, either using $1/d$ \cite{larged1,larged2} or $1/n$ \cite{syrom18} as a small parameter, with $d$ the number of space dimensions and $n$ the triplon occupation number. These approaches have been shown to capture the quantum phase transition between paramagnetic and ordered phases, albeit asymptotically with mean-field exponents. Recently, a Schwinger-boson large-$N$ expansion has been proposed which operates in the SU(4) space of dimers \cite{batista25}. A diagrammatic implementation of the hard-core constraint has also been used, but is restricted to the paramagnetic phase \cite{kotov98}. Generalizing any of these techniques to the case with quenched disorder requires large-scale computational effort which is left for future work.


\section{Real-space bond-operator theory}

The numerical computations for the vacancy-doped system are performed using the real-space version of linearized bond-operator theory, as introduced in Ref.~\onlinecite{vojta13}. In the following we briefly summarize the method, and we refer the reader to Refs.~\onlinecite{vojta13,joshi26} for details.

The method starts by determining the inhomogeneous dimer product state given by Eq.~{\eqproduct} of the main text. This can be done efficiently in an iterative procedure equivalent to dimer mean-field theory \cite{vojta13}. The iteration generically converges to a single-domain antiferromagnet (or altermagnet), even in the vacancy-doped case.
The local SU(4) Hilbert space per dimer is then transformed in order to introduce three excitation operators per dimer that are orthogonal to the local ground state \cite{bop_gen}. The Hamiltonian is re-written using these operators, and the resulting bilinear piece, Eq.~{\eqhtwo} of the main text, is diagonalized using a Bogoliubov transformation to obtain the Gaussian fluctuation modes and their energies of the dimer product state.
For the numerical Bogoliubov implementation, we follow Ref.~\onlinecite{wessel05}, using standard LAPACK routines.
In a paramagnetic dimer phase, the modes represent its triplon excitations.
In contrast, in a symmetry-broken phase, the modes include both transverse and longitudinal (Higgs) excitations \cite{bop_gen,larged1,larged2}.

For a system with $N$ dimer sites, there are $3N$ modes. In the present case with collinear order, the longitudinal modes decouple. As the Bogoliubov structure doubles the matrix size, the numerical diagonalization involves a $4N\times 4N$ block for the transverse modes and a $2N\times 2N$ block for the longitudinal modes. We note that the transverse sector can be further decoupled by switching from $t_{x,y}$ to $t_{\pm}$; we did not make use of this possibility.
We used system sizes $N=L^2$ and averaged numerical results over $N_{\rm dis}$ disorder realizations. To enhance the momentum resolution, we additionally averaged over $L_b^2$ twisted boundary conditions, equivalent to $L_b^2$ periodically repeated supercells. Most results shown have been obtained with $L=64$, $L_b=2$, $N_{\rm dis}=10$.

To simulate a disordered system, we remove each of the $2N$ spins with a probability of $x$. A vacancy is implemented by setting all exchange couplings connecting the vacancy site to zero and adding a large local magnetic field, aligned with the anticipated magnetic order, to the spin on the vacancy site. This moves two of three excitation modes of the respective dimer to high energies, without removing the physical degree of freedom. Dimers with two vacancies occur and are treated similarly; then all three modes are moved to high energies.


\begin{figure*}
\includegraphics[width=\textwidth]{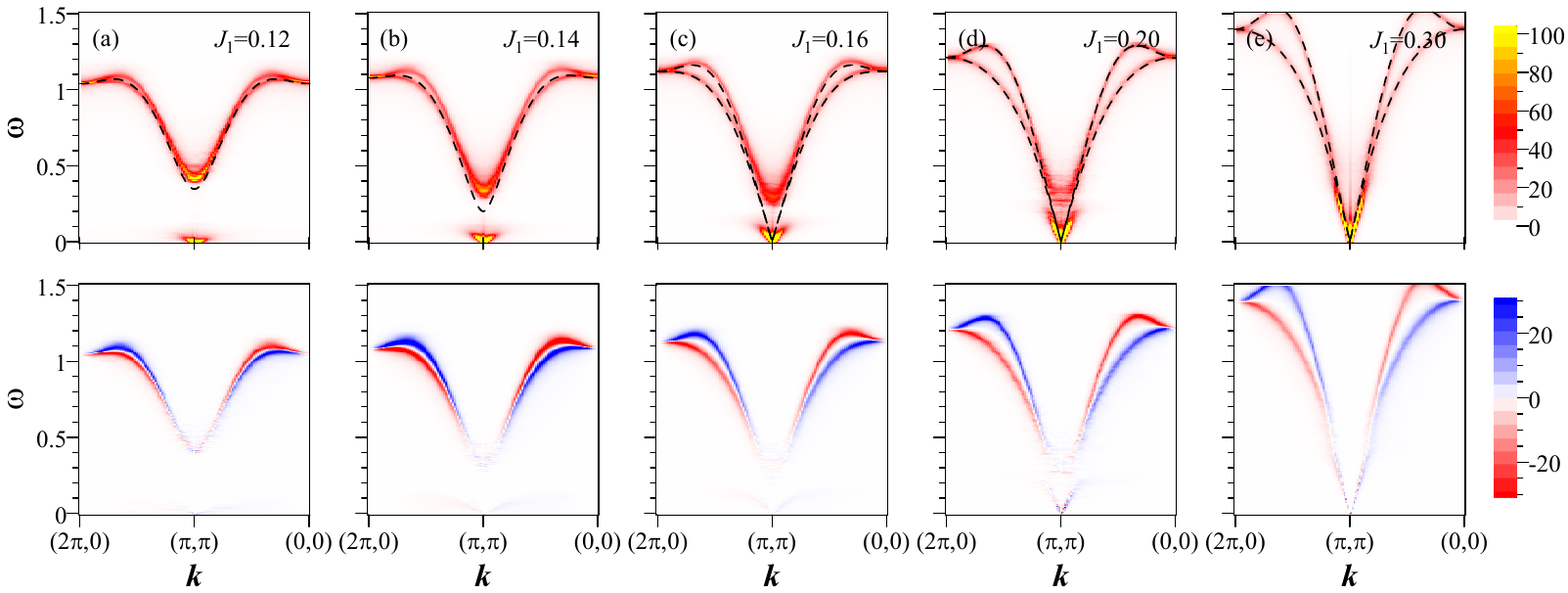}
\caption{
Excitation spectra of vacancy-induced altermagnetism across the clean-limit QPT, for a vacancy concentration of $x=5\%$ and $J_2=-0.2$. The tuning parameter is $J_1$ with
(a) $J_1=0.12$, (b) $J_1=0.14$, (c) $J_1=0.16$, (d) $J_1=0.20$, and (e) $J_1=0.30$; the clean-limit QPT is located at $J_1=0.15$.
The dashed lines represent the clean-limit mode dispersions.
Top: Transverse dynamical susceptibility $\chi''_\perp(\bvec{k},\w)$.
Bottom: Chirality-resolved dynamical susceptibility $\chi''_{\mathrm{ch.}}(\bvec{k},\w)$.
}
\label{fig:compcpl}
\end{figure*}

\section{Additional numerical results}

Here we show additional results obtained from the real-space bond-operator theory which illustrate defect-induced altermagnetism.

Fig.~\ref{fig:compcpl} illustrates the evolution of the excitation spectra, more precisely both $\chi_\perp$ and $\chi_{\rm ch}$, across the dimer--altermagnet transition of the clean system.
We keep the vacancy concentration at $5\%$ and vary $J_1$, with the QPT located at $J_1=0.15$ for the parameters chosen. The altermagnetic splitting, present for all $J_1$, increases with $J_1$, see also Fig.~{\figsplit} of the main text. The QPT is smeared, and a crossover from a spectrum consisting of gapped triplons with weak splitting plus small low-energy defect-induced weight, realized for $J_\perp \gg \sumjj$ in Figs.~\ref{fig:compcpl}(a,b), to disorder-broadened altermagnons, seen for $J_\perp \ll \sumjj$ in Figs.~\ref{fig:compcpl}(e), is clearly visible.

\begin{figure*}
\includegraphics[width=\textwidth]{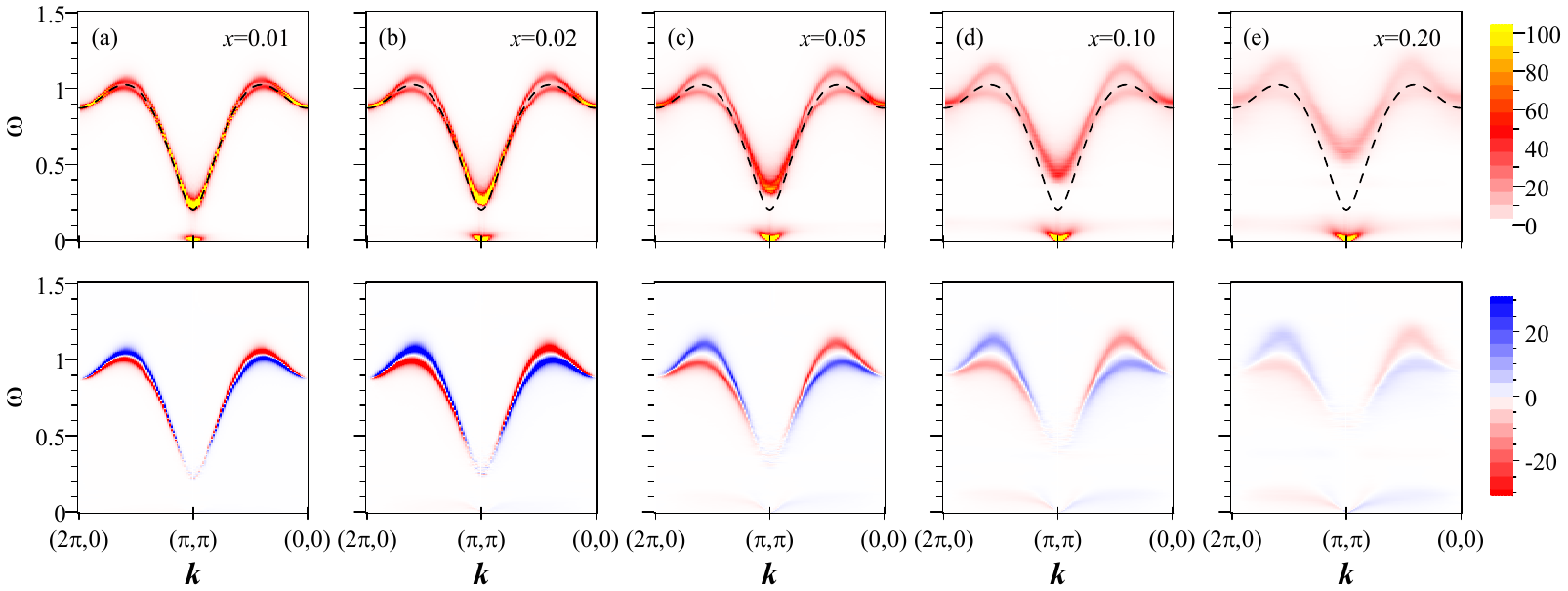}
\caption{
Concentration dependence of the excitation spectra of vacancy-induced altermagnetism, for $J_1=0.09$, $J_2=-0.3$, and vacancy concentrations
(a) $x=0.01$, (b) $x=0.02$, (c) $x=0.05$, (d) $x=0.1$, and (e) $x=0.2$.
The dashed lines represent the clean-limit mode dispersion.
Top: Transverse dynamical susceptibility $\chi''_\perp(\bvec{k},\w)$.
Bottom: Chirality-resolved dynamical susceptibility $\chi''_{\mathrm{ch.}}(\bvec{k},\w)$.
}
\label{fig:compdis}
\end{figure*}

In Fig.~\ref{fig:compdis} we show the dependence of the excitation spectra on the defect concentration. The model parameters are the same as in Fig.~{\figdsf} of the main text; hence the data for $x=0.05$ are that shown in the bottom row of Fig.~{\figdsf}. As expected, both the disorder-induced broadening and the altermagnetic mode splitting increase with $x$. Remarkably, the splitting remains well discernible in $\chi_{\rm ch}$ down to 1\% defect concentration.

\begin{figure*}
\includegraphics[width=\textwidth]{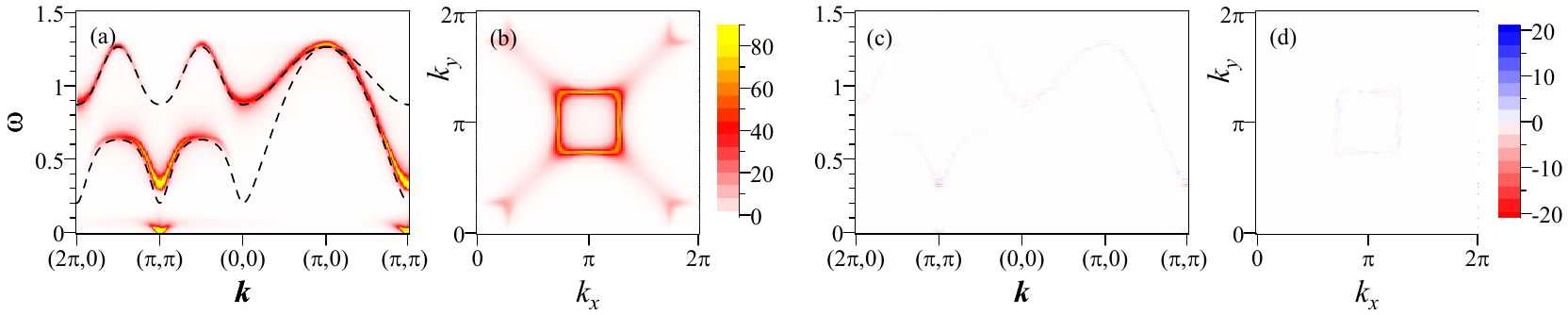}
\caption{
Excitation spectra of a bilayer with 5\% vacancies as in Fig.~{\figdsf} of the main text, but now for AA stacking with $J_1=0.09$, $J_2=-0.3$. 
(a,b): Transverse dynamical susceptibility $\chi''_\perp(\bvec{k},\w)$.
(c,d): Chirality-resolved dynamical susceptibility $\chi''_{\mathrm{ch.}}(\bvec{k},\w)$.
The dashed lines in (a) represent the clean-limit triplon dispersion; the cut in (b,d) is taken at $\w=0.6$.
The system displays vacancy-induced antiferromagnetism, with no altermagnetic mode splitting.
}
\label{fig:specaa}
\end{figure*}

As a cross-check of our symmetry considerations, we have also studied the AA-stacked bilayer. As explained in the main paper, AA stacking of two checkerboard layers realizes a conventional antiferromagnet, because the combination $R_{\hat{n}}(\pi)P_{12}$ of $\pi$ spin rotation and layer exchange is a symmetry of the ordered state. Numerical results for the excitation spectra of an AA-stacked system with 5\% vacancies are shown in Fig.~\ref{fig:specaa}. The transverse susceptibility $\chi_\perp$ in Fig.~\ref{fig:specaa}(a,b) shows two triplon branches - as opposed to one for AB stacking - with disorder-induced mode broadening plus low-energy spectral weight signalling inhomogeneous magnetic order. Most importantly, the chirality-resolved susceptibility $\chi_{\rm ch}$, Fig.~\ref{fig:specaa}(c,d), vanishes apart from a small residual signal arising from imperfect disorder averaging.

\section{Low-energy field theory for vacancy response}

\subsection{Nonlinear Sigma Model (NLSM) for clean bilayer checkerboard lattice}

We follow the derivation of a checkerboard lattice Heisenberg model from Ref.~\onlinecite{burkard26}, writing the spin in layer $l=1,2$ at the position $\bvec{r}$ of a given dimer as $\vec{S}_l(\bvec{r}) = (-1)^\bvec{r} (-1)^{l-1} \vec{N}_l(\bvec{r}) \sqrt{S^2 - \vec{M}_l(\bvec{r})^2} + \vec{M}_l(\bvec{r})$.
Using $S \gg |\vec{M}|$ and assuming that $\vec{N}_l,\vec{M}_l$ vary slowly compared to the lattice spacing (which is set to unity, $a=1$), we perform a gradient expansion.
We arrive at the Hamiltonian density for each layer
\begin{equation}
	\mathcal{H}_l = \frac{1}{2 \chi_0} \vec{M}_l^2 + S^2 \frac{\rho^{(l)}}{2} (\nabla \vec{N}_l)^2 + S J_A^{(l)} (-1)^{l-1} \vec{M}_l \cdot 2 \partial_x \partial_y \vec{N}_l + (-1)^{l-1} \lambda_l \vec{M}_l \cdot \vec{N}_l + \mu_l (\vec{N}_l^2 - 1)
\end{equation}
where the susceptibility $\chi_0 = 1/ (8 J_1)$, the stiffness $\rho^{(l)} = J_1 - J_2^{(l)} - J_2^{\prime(l)}$ and $J_A^{(l)} = J_2^{(l)} - J_2^{\prime(l)}$ is the altermagnetic coupling within each separate layer. Further, $\lambda_l$ and $\mu_l$ are Lagrange multiplier fields that enforce the $\vec{N}_l \perp \vec{M}_l$ and normalization of $\vec{N}_l$, respectively.

For the interlayer interaction $H_\perp = J_\perp \sum_\bvec{r} \vec{S}_1(\bvec{r}) \cdot \vec{S}_2(\bvec{r})$, we write
\begin{equation} \label{eq:h-perp}
	\mathcal{H}_\perp =  J_\perp \left[- S^2 \vec{N}_1(\bvec{r}) \cdot \vec{N}_2(\bvec{r}) \left(1 - \frac{\vec{M}_1^2+ \vec{M}_2^2}{2 S^2} \right) + \vec{M}_1 \cdot \vec{M}_2 \right].
\end{equation}
The Nonlinear Sigma Model for the bilayer system can then be written as $Z = \int \mathcal{D}[\vec{N}_1,\vec{N}_2,\vec{M}_1,\vec{M}_2] \eu^{-S_\mathrm{b}}$ with the imaginary-time action
\begin{equation} \label{eq:s-clean-tot}
	S_\mathrm{b} =  \sum_{l=1,2} \sum_{\text{dimers}\ i} (-1)^{l-1+i} \int \du \tau \ \iu S \vec{A}_l\big(\vec{N}_l(\bvec{r}_i)\big) \cdot \partial_\tau \vec{N}_l + \int \du \tau \int \du^2 \bvec{r} \left[ \sum_{l=1,2} \left(- \iu\vec{M}_l \cdot \left(\vec{N}_l \times \partial_\tau \vec{N}_l \right)  + \mathcal{H}_l \right) + \mathcal{H}_\perp \right],
\end{equation}
where $\vec{A}_l \equiv \vec{A}_l\big(\vec{N}_l\big)$ is the Berry connection arising from the geometry of the order-parameter manifold, satisfying $\nabla \times \vec{A}_l = \vec{N}_l$.

In the paramagnetic phase where $J_\perp$ is the dominant coupling, the first term in Eq.~\eqref{eq:h-perp} energetically favors configurations where the staggered magnetization fields in the two layers are locked together. We therefore identify $\vec{N}_1 = \vec{N}_2 \equiv \vec{N} \ \forall \bvec{r},\tau$.

Then, the staggered Berry phase terms associated with each dimer cancel and the intralayer interactions contributions reduce to
\begin{equation}
	\mathcal{H}_1 + \mathcal{H}_2 = \frac{1}{2\chi_0} \left( \vec{M}_1^2 + \vec{M}_2^2 \right) + \frac{S^2 \rho_b}{2} (\nabla \vec{N})^2 +  S \left(J_A^{(1)} \vec{M}_1 - J_A^{(2)} \vec{M}_2 \right) \cdot 2 \partial_x \partial_y \vec{N} +(\lambda_1 \vec{M}_1 - \lambda_2 \vec{M}_2 ) \cdot \vec{N} + \mu (\vec{N}^2-1),
\end{equation}
where $\rho_b = \rho^{(1)} + \rho^{(2)}$. The interlayer interaction becomes
\begin{equation}
	\mathcal{H}_\perp = - J_\perp S^2 + \frac{J_\perp}{2} \left(\vec{M}_1 + \vec{M}_2 \right)^2.
\end{equation}
While it may be tempting to further constrain $\vec{M}_1 = - \vec{M}_2$ at this point, note that from Eq.~\eqref{eq:s-clean-tot} the dynamics of the staggered magnetization $\vec{N}$ couples to the total magnetization, i.e.~$(\vec{M}_1 + \vec{M}_2) \cdot \vec{N} \times \partial_\tau \vec{N}$.
Instead, we integrate out $\vec{M}_1$ and $\vec{M}_2$. From $\delta S / \delta \vec{M}_l \overset{!}{=} 0$ we obtain
\begin{equation}
	0 \overset{!}{=} -\iu \vec{N} \times \partial_\tau \vec{N} + \frac{1}{\chi_0} \vec{M}_l + 2 S (-1)^{l-1} J_A^{(l)} \partial_x \partial_y \vec{N} + (-1)^{l-1} \lambda_l \vec{N} + J_\perp (\vec{M}_1 + \vec{M}_2).
\end{equation}
To eliminate the Lagrange multiplier $\lambda_l$, we exploit $\vec{N}^2 = 1$ and $\vec{N} \cdot \vec{M}_l = 0$, yielding
\begin{equation}
	\lambda_l = - J_A^{(l)} S \vec{N} \cdot 2 \partial_x \partial_y \vec{N}
\end{equation}
It is convenient to introduce the total magnetization $\vec{M}_\mathrm{tot} = \vec{M}_1 + \vec{M}_2$ and the magnetization difference $\vec{M}_\mathrm{diff} = \vec{M}_1 - \vec{M}_2$. We then obtain
\begin{subequations}\begin{align}
	\vec{M}_\mathrm{tot} &= \frac{2 \chi_0}{1 + 		2 J_\perp \chi_0} \left[\iu \vec{N} \times \partial_\tau \vec{N} - J_A S\left( 2 \partial_x \partial_y \vec{N} - (\vec{N} \cdot 2 \partial_x \partial_y \vec{N}) \vec{N} \right) \right] \label{eq:m-tot}\\
	\vec{M}_\mathrm{diff} &= -2 \chi_0 J_L S \left( 2 \partial_x \partial_y \vec{N} - (\vec{N} \cdot 2 \partial_x \partial_y \vec{N}) \vec{N} \right) \label{eq:m-diff}
\end{align} \end{subequations}
where we defined $J_A \equiv \big(J_A^{(1)} - J_A^{(2)}\big)/2$ and $J_L \equiv \big(J_A^{(1)} + J_A^{(2)}\big)/2$.
The total magnetization of the system in Eq.~\eqref{eq:m-tot} is comprised of two contributions: the first one arises from the dynamics of the staggered magnetization (since $\vec{M}$ and $\vec{N}$ are conjugate variables).
The second term in Eq.~\eqref{eq:m-tot} is a hallmark feature of altermagnetism, once $\vec{N}$ orders: spatial textures of $\vec{N}$ with $d_{xy}$-wave form factors produce a finite magnetization, because $\vec{M}$ and appropriate (spatial) multipoles of $\vec{N}$ have the same symmetry.
We contrast this with conventional antiferromagnetism, e.g. encountered in the ordered phase of the AA-stacked bilayer:
here, the coupling is symmetry-forbidden, since $\vec{M}_\mathrm{tot}$ is even under layer-exchange $P_{12}$ while $P_{12}: \vec{N} \to - \vec{N}$, which is in line with vanishing $J_A=0$ for the AA stacking.

Conversely, Eq.~\eqref{eq:m-diff} shows that a finite layer-contrasting magnetization can arise from spatial multipoles of $\vec{N}$, see also an analogous discussion of ``compensated altermagnetism'' in a system with itinerant electrons in Ref.~\cite{meier26}.
In the case of AB-stacking, where $J_2^{(1)} = J_2^{\prime(2)}$ and $J_2^{(2)} =  J_2^{\prime(1)}=0$ imply $J_A^{(1)} = - J_A^{(2)}$, this coupling vanishes,  $J_L =0$, consistent with the $C_{4}^{(\mathrm{s})} P_{12}$-symmetry of the AB stacking.
However, we note that for more general choices of couplings, both altermagnetism and layer-resolved altermagnetism may coexist.

We rewrite $S$ in terms of $\vec{M}_\mathrm{tot}$ and
$\vec{M}_\mathrm{diff}$ and then use Eqs.~\eqref{eq:m-tot} and \eqref{eq:m-diff} to integrate them out, yielding, up to field-independent contributions,
\begin{multline} \label{eq:s-n-only}
S^\mathrm{bulk} = \int \du \tau \int \du^2 \bvec{r} \bigg[\frac{\chi_\mathrm{eff}}{2} (\partial_\tau \vec{N})^2 + \frac{S^2 \rho_b}{2} (\nabla \vec{N})^2 + \iu \chi_\mathrm{eff} J_A S \vec{N} \cdot \left(\partial_\tau\vec{N}\times 2\partial_x\partial_y\vec{N} \right) \\
 - S^2 \left( \frac{\chi_\mathrm{eff} J_A^2}{2} + \chi_0 J_L^2 \right) \left[ \big(2\partial_x\partial_y\vec{N}\big)^2 - \big(\vec{N}\cdot 2\partial_x\partial_y\vec{N}\big)^2 \right] + \mu (\vec{N}^2-1)  \bigg],
\end{multline}
where we define the magnetic susceptibility of the bilayer system as
\begin{equation}
	\chi_\mathrm{eff} = \frac{2\chi_0}{1+2J_\perp\chi_0}.
\end{equation}
Note that the third term in Eq.~\eqref{eq:s-n-only} was previously derived in Ref.~\cite{lundemo25}. In the ordered phase, where $\vec{N} \neq 0$ condenses, it is responsible for the altermagnetic splitting of transverse magnon excitations (Goldstone modes).

\subsection{Vacancy-induced defect terms in NLSM}

We now consider the AB-stacked bilayer checkerboard lattice (such that $J_A = J_2$ and $J_L = 0$) and introduce a single vacancy, without loss of generality in layer 1 at the dimer at position $\bvec{r}=0$, which is an $A$-type dimer.
The microscopic Hamiltonian can then be partitioned into
\begin{equation} \label{eq:h-nlsm-vac}
	H = H_\mathrm{bulk} + H_{-J,0} + H_{-\perp,0}  + H_{\mathrm{orphan},l=2},
\end{equation}
where 
\begin{subequations}
	\begin{align}
		H_{-J,0} &= - J_1 \sum_{\mu= \pm \hat{x},\pm\hat{y}} \sum_{l=1,2} \vec{S}_{0,l} \cdot \vec{S}_{\mu,l} - J_2 \sum_{\mu = \pm(\hat{x} + \hat{y})} \vec{S}_{0,l=1} \cdot \vec{S}_{\mu,l=1} - J_2 \sum_{\mu = \pm(\hat{x} - \hat{y})} \vec{S}_{0,l=2} \cdot \vec{S}_{\mu,l=2} \\
		H_{-\perp,0} &= - J_\perp \vec{S}_{0,l=1} \cdot \vec{S}_{0,l=2} \\
		H_{\mathrm{orphan},l=2} &= J_1 \sum_{\mu= \pm \hat{x},\pm\hat{y}} \vec{S}_{0,l=2} \cdot \vec{S}_{\mu,l=2} + J_2 \sum_{\mu = \pm(\hat{x} - \hat{y})} \vec{S}_{0,l=2} \cdot \vec{S}_{\mu,l=2}
	\end{align}
\end{subequations}
are chosen such that $H_{-J,0}$  removes all intralayer exchange interactions to the dimer that contains the vacancy, $H_{-\perp,0}$ removes the interlayer interaction for the dimer at which the vacancy is placed, and $H_{\mathrm{orphan},l=2}$ adds back couplings between the ``orphan'' spin-1/2 (in layer 2, at the dimer $\bvec{r} = 0$) and the neighboring (intact) dimers in layer 2.

With a focus on the large-$J_\perp$ limit, we assume a locking of the staggered magnetization fields in the two layers and use $\vec{S}_{l}(\bvec{r}) = (-1)^\bvec{r} (-1)^{l-1} \vec{N}(\bvec{r}) \sqrt{S^2 - \vec{M}_\mathrm{tot}(\bvec{r})^2/4} + \frac{1}{2} \vec{M}_{\mathrm{tot}}(\bvec{r})$ to expand $H_{-J,0} + H_{-\perp,0}$, which yields the densities\footnote{Formally, the gradient expansion introduces $\sim - \frac{1}{2 \chi_0}\vec{M}^2 \delta(\bvec{r})$, which upon combining with the bulk counterpart $\frac{1}{4 \chi_0} \vec{M}^2$ appears to produce isolated divergences in the corresponding partition function. This is an artifact of using the gradient expansion at this isolated defect, and, as we argue below, these contributions can be neglected in the limit $J_\perp \gg J_1,|J_2|$, where the (bulk) saddle point solution for $\vec{M}$ is used.}
\begin{equation}
	\mathcal{H}_{-J} + \mathcal{H}_{-\perp} = \delta(\bvec{r}) \left[- \frac{1}{2\chi_0} \vec{M}^2 + S^2 \rho_b \vec{N} \cdot \nabla^2 \vec{N} - S J_A \left( \vec{M} \cdot 2 \partial_x \partial_y \vec{N} + \vec{N} \cdot 2 \partial_x \partial_y \vec{M}\right) - \frac{J_\perp}{2} \vec{M}^2  \right],
\end{equation}
where we have written $\vec{M} \equiv \vec{M}_\mathrm{tot}$ for ease of notation.
We now write the ``orphan'' spin $\vec{S}_{0,l=2}$ in $H_{\mathrm{orphan},l=2}$ as $\vec{S}_{0,l=2} = - S\vec{n}$, i.e.~in terms of a single spin-$S$ moment with unit vector $\vec{n}(\tau)$. We choose a sign convention such that $\vec{n}$ follows the staggered magnetization of the clean (bulk) system at that site.
The corresponding Hamiltonian density reads
\begin{equation}
	\mathcal{H}_{\mathrm{orphan},l=2} = -S \vec{n} \cdot \left[ S \sumjj \vec{N} + \frac{S \rho_b}{2} \nabla^2 \vec{N} + S J_A 2\partial_x \partial_y \vec{N} + \frac{4J_1+2 J_2}{2} \vec{M} \right]\delta(\bvec{r}).
\end{equation}
Finally, we note that removing a dimer further requires us to subtract the corresponding dynamical magnetization term from the bulk action, i.e.~the second term in Eq.~\eqref{eq:s-clean-tot} upon identifying $\vec{N}_1 = \vec{N}_2 \equiv \vec{N}$ and using $\vec{M} \equiv \vec{M}_\mathrm{tot} = \vec{M}_1 + \vec{M}_2$, while the corresponding topological Berry phases cancel for each dimer.
We further add back a single topological Berry phase term for the orphan moment $\vec{n}$, arising from the coherent-state path integral, such that the full action for the system with a vacancy becomes
\begin{equation} \label{eq:s-tot-with-vac}
	S = S^\mathrm{bulk}[\vec{N},\vec{M}] + \int \du \tau \, \left[\iu\vec{M} \cdot (\vec{N} \times \partial_\tau \vec{N})\right]_{\bvec{r}=0} -\iu S \int \du \tau \vec{A}(\vec{n}) \cdot \partial_\tau \vec{n} + \int \du \tau \int \du^2 \bvec{r} \left( \mathcal{H}_{-J} + \mathcal{H}_{-\perp} + \mathcal{H}_{\mathrm{orphan},l=2} \right).
\end{equation}
As before, the Berry connection satisfies $\nabla_{\vec{n}} \times \vec{A}(\vec{n})  = \vec{n}$.
To obtain an effective action for the staggered magnetization field and impurity moment alone, we now integrate out $\vec{M}$ from Eq.~\eqref{eq:s-tot-with-vac}.
Under the assumption that we are deep in the paramagnetic regime with $J_\perp \gg J_1,|J_2|$ (and, equivalently, $\chi_\mathrm{eff} \ll \chi_0,|J_A|^{-1},\rho_b^{-1}$), we may use to first approximation the bulk saddle-point value as given in Eq.~\eqref{eq:m-tot}, since vacancy-induced canting corrections to the total magnetization are expected to occur at order $\max(J_1,|J_2|) / J_\perp$.

Thus, to lowest order, we arrive at the effective action
\begin{multline} \label{eq:s-tot-eff-n}
	S = S^\mathrm{bulk}[\vec{N}] - \iu S \int \du \tau \vec{A}(\vec{n})\cdot \partial_\tau \vec{n} \\
	+ \int \du \tau \left[ -\frac{\chi_\mathrm{eff}}{2} \big(\partial_\tau \vec{N}\big)^2 + S^2 \rho_b \vec{N} \cdot \nabla^2 \vec{N}   - S^2 \vec{n} \cdot \Big( \sumjj + \frac{ \rho_b}{2} \nabla^2 + J_A 2 \partial_x \partial_y  \Big)\vec{N} \right]_{\bvec{r}=0}
\end{multline}
Note that this action has been derived for a vacancy on an $A$-type dimer in layer $l=1$.
To generalize to arbitrary vacancy positions, first note that $P_{12} T_{\hat{x}}$ is a symmetry of the AB stacking and preserves the staggered magnetization field $\vec{N}$ while mapping $(A,l=1) \leftrightarrow (B,l=2)$.
Finally, note that vacancies at $(A,l=1)$ and $(B,l=1)$ are related by a plaquette-centered $C_4^{(\mathrm{p})}$ lattice rotation. Since $\vec{N}$, $\vec{n}$ and $2 \partial_x \partial_y$ are odd under $C_4^{(\mathrm{p})}$, we may thus generalize Eq.~\eqref{eq:s-tot-eff-n} to all sublattice sites by multiplying the impurity moment's Berry phase contribution and the $J_A$-term by a phase factor $\eta_{s,l} = (-1)^s (-1)^{l-1}$, where $(-1)^s = \pm 1$ for $A$($B$) sublattices.

\subsection{Vacancy-induced textures in disordered phase}

In the quantum dimer paramagnetic phase, the staggered magnetization $\vec{N}$ is disordered. Rather than using the NLSM with a fixed-length field $\vec{N}$, the paramagnetic phase is more conveniently described in terms of a (massive) $\phi^4$ theory.
Technically, this corresponds to relaxing the normalization constraint of $\vec{N}$ which we implement by adding a quadratic term for the Lagrange multiplier field $\mu = \mu(\bvec{r},\tau)$, i.e.~the pertinent term of the action becomes
\begin{equation} \label{eq:bulk-soften}
	\int\du \tau \int\du^2 \bvec{r} \,\mu(\vec{N}^2 - 1) \to \int\du \tau  \int\du^2 \bvec{r} \left[\iu \mu(\vec{\phi}^2 -1) + \frac{K}{2} \mu^2 \right],
\end{equation}
where we further introduce the notation for the staggered magnetization field $\vec{\phi}(\bvec{r},\tau)$ in the ``soft'' theory. Here, $K$ is a control parameter that recovers the \emph{exact} unit-length constraint in the limit $K\to 0$.
Integrating out the field $\mu$ then generates $\sim (\vec{\phi}^2-1)^2 / (2 K)$, which can be absorbed in a redefinition of the effective couplings in a $\phi^4$-theory.

We then arrive at a theory for the soft order parameter field coupled to the vacancy moment $\vec{n}$ as in Ref.~\cite{vojta00},
\begin{equation}
	Z = \int \mathcal{D}[\vec{\phi}(\bvec{r},\tau),\vec{n}(\tau)] \ \eu^{-S_\mathrm{b}[\phi]-S_\mathrm{m}[\vec{n}]-S_\mathrm{bm}[\vec{n},\vec{\phi}]}
\end{equation}
where, upon rescaling $\phi \to \phi /\sqrt{\chi_\mathrm{eff}}$, we have the effective theory
\begin{subequations}\begin{align}
	S_\mathrm{b}[\phi] &= \int \du \tau \int \du^2 \bvec{r} \left[ \frac{1}{2} (\partial_\tau \vec{\phi})^2 + \frac{c^2}{2} (\nabla \vec{\phi})^2 + \iu g_\mathrm{A} \vec{\phi} \cdot (\partial_\tau \vec{\phi} \times 2 \partial_x \partial_y \vec{\phi}) + \frac{r_0}{2} \vec{\phi}^2 + \frac{u}{4} \big( \vec{\phi}^2 \big)^2 \right] \label{eq:s-bulk-phi} \\
	S_\mathrm{m}[\vec{n}] &= \int \du \tau \left[- \eta_{s,l} \iu S \vec{A}(\vec{n}) \cdot \partial_\tau \vec{n}  \right] \label{eq:s-loc} \\
	S_\mathrm{bm}[ \vec{n},\vec{\phi}] &= \int \du \tau \Big[ -\gamma_0 \vec{n} \cdot \vec\phi(\bvec{r}=0) - \eta_{s,l} \gamma_A \vec{n} \cdot 2 \partial_x \partial_y \vec{\phi}(\bvec{r}=0) - \gamma_b \vec{n} \cdot \nabla^2 \vec{\phi}(\bvec{r}=0)  \Big] \label{eq:s-vac-n-phi}
\end{align}\end{subequations}
where, for AB stacking, the bare couplings obtained from the
gradient expansion are $c^2 = \rho_b S^2/\chi_\mathrm{eff}$, $g_A = J_2 S/\sqrt{\chi_\mathrm{eff}}$, $\gamma_0 = S^2 \sumjj/\sqrt{\chi_\mathrm{eff}}$, $\gamma_A = S^2 J_2/\sqrt{\chi_\mathrm{eff}}$, and $\gamma_b = S^2 \rho_b/(2\sqrt{\chi_\mathrm{eff}})$.
The parameters $r_0$ and $u$ are effective couplings which we do not match to any bare UV coupling.
Importantly, $r_0$ can be treated as a tuning parameter that controls the phase transition, in the Gaussian approximation the disordered phase is encountered for $r_0 > 0$.

In writing Eqs.~\eqref{eq:s-bulk-phi}–\eqref{eq:s-vac-n-phi}, we have omitted irrelevant local modifications of the bulk kinetic energy and spin stiffness, which do not contribute to the magnetization textures at first order in the defect couplings.
We retain the leading altermagnetic contributions to both the bulk and impurity actions.

\subsubsection{Staggered magnetization}

We determine the vacancy-induced staggered magnetization in ``bare'' perturbation theory to first order in the defect couplings.
For this, we write (we consider $\tau = 0$ without loss of generality and use Einstein summation convention for $a=x,y,z$ etc.)
\begin{align}
	\langle \phi^a(\bvec{r},\tau=0) \rangle_\gamma &= \frac{1}{Z} \int \mathcal{D}[\vec \phi, \vec{n}]\phi^a(\bvec{r},0) \eu^{-S_\mathrm{b} - S_\mathrm{m} - S_\mathrm{bm}} \nonumber\\
	& \approx  \int\du \tau \Big[ \langle n^b(\tau) \rangle_\mathrm{m} \left( \gamma_0 + \eta_{s,l} \gamma_A 2 \partial_x \partial_y + \gamma_b \nabla^2 \right) \langle \phi^b(\bvec{r}=0,\tau) \phi^a(\bvec{r},0) \rangle_\mathrm{b}  \Big].
\end{align}
Here, $\langle \cdot \rangle_\mathrm{m}$ denotes the expectation value with respect to the local moment action in Eq.~\eqref{eq:s-loc}.
By construction, this corresponds to a coherent-state path integral of a spin $S$, such that the uncompensated local moment is obtained as $\vec{S}_\mathrm{imp} = -S \eta_{s,l} \vec{n}$.
For simplicity, we neglect the impurity dynamics and fix the orientation of the local staggered field along some axis $\hat{n}_0$ in spin space, such that $\langle \vec{n}(\tau) \rangle_\mathrm{m} = \hat{n}_0$ for all $\tau$.

The propagator of the bulk theory \eqref{eq:s-bulk-phi} in the paramagnetic phase, which in the Gaussian approximation occurs for $r_0>0$, reads $G^{ab}(\iu \omega,\bvec{q}) = \delta^{a b} (\omega^2 + c^2 |\bvec{q}|^2 + m^2)^{-1}$ with $m^2=r_0 > 0$ denoting the bare squared mass of the theory.
We then obtain
\begin{equation}
	\int \du \tau \langle \phi^b(0,\tau) \phi^a(\bvec{r},0) \rangle_\mathrm{b} = \delta^{a b} \int \frac{\du^2 \bvec{q}}{(2\pi)^2} \frac{\eu^{\iu \bvec{q} \cdot \bvec{r}}}{c^2 |\bvec{q}|^2 + m^2} \equiv \frac{\delta^{a b}}{2\pi c^2} K_0(|\bvec{r}|/ \xi),
\end{equation}
where $K_n(z)$ denote the modified Bessel functions of second kind with large-$z$ asymptotes $K_n(z)\sim \eu^{-z} \sqrt{\pi/(2z)}$ for $n \geq 0$, and $\xi = c/m$ is the correlation length in the paramagnetic phase, controlled by the mass $m$ which is a function of the distance from the critical point.

We finally arrive at
\begin{equation} \label{eq:vec-phi}
	\langle \vec{\phi}(\bvec{r},\tau) \rangle_\gamma \approx \hat{n}_0 \frac{1}{2 \pi c^2} \left[ \left(\gamma_0 + \frac{\gamma_b}{\xi^2} \right)  K_0\big(\xi^{-1}|\bvec{r}|\big) +  \eta_{s,l} \frac{\gamma_A}{\xi^2} \sin(2 \theta) K_2 \big(\xi^{-1} |\bvec{r}|  \big)  \right],
\end{equation}
where we write $\bvec{r} = |\bvec{r}| (\cos \theta, \sin \theta)^\top$.
This implies that $\gamma_A$, generated by ``altermagnetic'' couplings, leads to a $d_{xy}$-wave distortion of the staggered magnetization. The direction of this anisotropy is along orthogonal preferred diagonals for vacancies, i.e.~vacancies on A sublattice dimers in layer $l=1(2)$ induce the same distortion as B sublattice vacancies in layer $l=2(1)$.
Eq.~\eqref{eq:vec-phi} corresponds to Eq.~(6) of the main text, where we have dropped the contribution $\sim \gamma_b /\xi^2$ for clarity.

For a vacancy in layer $l$ at position $\bvec{R}$ (corresponding to sublattice $s$), the vacancy-induced profile is given by
\begin{equation}
	\langle \vec{S}_1({\bvec{r}}+\bvec{R}) - \vec{S}_2({\bvec{r}}+\bvec{R}) \rangle_\gamma \sim  \frac{2S}{\sqrt{\chi_\mathrm{eff}}}  (-1)^\bvec{r} \eta_s \langle \vec{\phi}(\bvec{r}) \rangle_\gamma,
\end{equation}
where $\eta_s = \pm1$ for $A$($B$)-sublattice dimers.

\subsubsection{Uniform magnetization}

To evaluate the vacancy-induced uniform magnetization in the paramagnetic phase for $\bvec{r} \neq 0$, we consider Eq.~\eqref{eq:m-tot} and adopt it to the soft-spin theory (recall the rescaling $\phi \to \phi/ \sqrt{\chi_\mathrm{eff}}$), arriving to lowest order at
\begin{equation} \label{eq:m-phi}
	\vec{M}_\mathrm{tot} \approx \iu \vec{\phi} \times \partial_\tau \vec{\phi} - \kappa_A 2 \partial_x \partial_y \vec{\phi} + \dots
\end{equation}
Note that we have omitted symmetry-allowed higher-order terms such as $\vec{\phi} (\vec \phi \cdot 2 \partial_x \partial_y \vec{\phi})$. Upon normal-ordering, these contribute to the effective coupling $\kappa_A$ which at bare matching is given by $\kappa_A = S J_A \sqrt{\chi_\mathrm{eff}}$.

Working to first order in the vacancy couplings, we obtain
\begin{equation}
	\langle \vec{M}_\mathrm{tot}(\bvec{r},\tau) \rangle \approx - \kappa_A 2 \partial_x \partial_y \langle \vec{\phi}(\bvec{r},\tau) \rangle_\gamma,
\end{equation}
which follows from the fact that three-point functions of the field $\phi$ vanish in a Gaussian approximation.
Again fixing the orientation of the local staggered field,
$\langle \vec{n} \rangle_\mathrm{m} = \hat{n}_0$, corresponding to a physical impurity moment $\langle \vec{S}_\mathrm{imp} \rangle = -S \eta_{s,l} \hat{n}_0$, we obtain to first order in the bulk-defect couplings\begin{equation}
\langle \vec{M}_{\mathrm{tot}}(\bvec{r},\tau) \rangle_\gamma \approx -\hat{n}_0 \frac{\kappa_A}{2\pi c^2\xi^2} \left[ \left(\gamma_0 + \frac{\gamma_b}{\xi^2} \right) \sin(2\theta)K_2\big(\xi^{-1} |\bvec{r}| \big) + \eta_{s,l} \frac{\gamma_A}{2\xi^2} \Big(K_0\big(\xi^{-1} |\bvec{r}| \big) -\cos(4\theta) K_4\big(\xi^{-1} |\bvec{r}| \big) \Big) \right].
\end{equation}
We thus observe that in the AB stacking geometry a vacancy induces a magnetization cloud \emph{to first order} in bulk-defect couplings, with a sublattice-independent  dominant $d_{xy}$ wave distortion. This is to be contrasted with the more conventional bilayer square-lattice quantum paramagnet (or the AA stacking-geometry which realizes conventional antiferromagnetism in the ordered phase), where the corresponding linear coupling between the uniform magnetization and spatial derivatives of the staggered field is symmetry-forbidden.
In these systems, the conventional contribution to the uniform magnetization arises at second order in the bulk-defect coupling, upon accounting for the quantum dynamics of the impurity spin~\cite{vojta00}.


\bibliography{amdimerdisorder.bib}
\bibliographystyle{apsrev4-2}